\documentclass[letterpaper,journal]{IEEEtran}
\usepackage{amsmath,amsfonts,amssymb}
\usepackage{algorithmic}
\usepackage{algorithm}
\usepackage{array}
\usepackage{textcomp}
\usepackage{stfloats}
\usepackage{url}
\usepackage{graphicx}
\usepackage{cite}
\usepackage{booktabs}
\usepackage[table]{xcolor}
\usepackage{tikz}
\usetikzlibrary{positioning,arrows.meta,calc,patterns,fit,backgrounds}
\usepackage[hidelinks]{hyperref}
\hypersetup{pdftitle={Freeze the Evidence: Bounding Sensitive-Record Exposure in Context-Dependent Release of Mobile Location Data},pdfauthor={Tran Thanh Lam Nguyen and Minh Hau Do},pdfsubject={CPS-Edge v1.9.20, preprint with supplementary material}}
\newcommand{\sysname}{CPS-Edge}

\newcommand{\E}{\mathcal{E}}
\newcommand{\W}{\mathcal{W}}
\newcommand{\T}{\mathsf{T}}
\newcommand{\F}{\mathsf{F}}
\newcommand{\U}{\mathsf{U}}
\newcommand{\eff}{\mathrm{eff}}
\newcommand{\Arec}{A_{\mathrm{rec}}}
\newcommand{\Aacc}{A_{\mathrm{acc}}}
\newcommand{\EXP}{\mathrm{EXP}}
\newcommand{\EXR}{\mathrm{EXR}}
\newcommand{\arm}[1]{\textsc{\MakeLowercase{#1}}}

\newtheorem{definition}{Definition}
\newtheorem{assumption}{Assumption}
\newtheorem{theorem}{Theorem}
\newtheorem{proposition}{Proposition}
\newtheorem{lemma}{Lemma}

\begin{document}

\title{Freeze the Evidence: Bounding Sensitive-Record Exposure in Context-Dependent Release of Mobile Location Data}

\author{Tran~Thanh~Lam~Nguyen and Minh~Hau~Do%
\thanks{T. T. L. Nguyen (corresponding author) and M. H. Do are with the Faculty of Information Technology, HCMC University of Technology and Engineering, Ho Chi Minh City, Vietnam (e-mail: lamntt@hcmute.edu.vn; dominhhau@hcmute.edu.vn).}}

\markboth{Nguyen and Do: Freeze the Evidence (preprint)}{Nguyen and Do: Freeze the Evidence (preprint)}

\maketitle

\begin{abstract}
An employee may share her location history with a supervisor while withholding records made at home. Which records can the supervisor obtain through repeated requests? \sysname{} stores a calibrated set of plausible contexts with each record and releases the record only if every feasible context permits access. We consider one inferred attribute and an unconditional prohibition on disclosure at home. Under full mediation and truthful sources, we prove that an at-home record can be disclosed without consent only if its original set excluded home. Adaptive conformal inference bounds the number of such errors under arbitrary distribution shifts, given a limit on misses awaiting correct feedback. Across 34 replayed ExtraSensory traces, requests targeted using reference labels exposed 58 records labelled at home with frozen evidence. Point predictions exposed 416 when applied per record and 543 when the entire interval used request-time context. In another workload, selected post hoc, recalibration reduced exposure from 52 records to 20, yet exposed three outside the original error set. With 10\% of labels, two daily prompts and a digest, enforcing the feedback limit reduced the share of permitted records returned within five minutes by 46.5--52.2 percentage points across ten runs. By the end, readers received 87.1--92.1\%.
\end{abstract}

\begin{IEEEkeywords}
Access control, context-aware authorization, conformal prediction, location privacy, mobile sensing, time series.
\end{IEEEkeywords}

\section{Introduction}
\label{sec:intro}

\IEEEPARstart{A}{lice} is a field technician. Her phone sends her location to her employer once a minute. Her supervisor, Bob, can see her location from 08:00 through 17:00 on working days. On days off, he can see it only while she is on call. In either case, Alice prohibits access to any location recorded while she is at home.

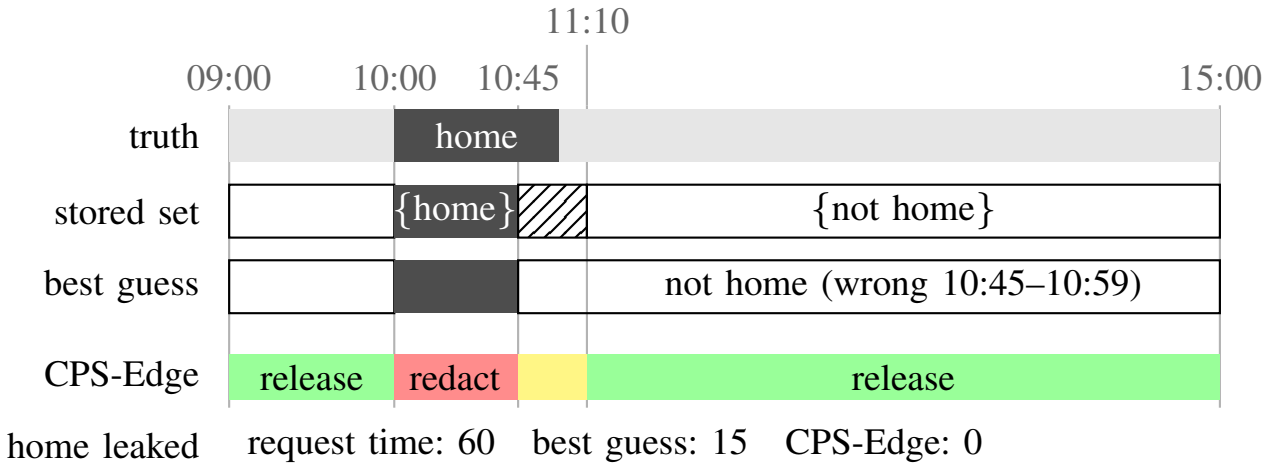
\begin{figure}[t]
\centering
\begin{tikzpicture}[x=0.0182cm,y=0.5cm,font=\scriptsize]
\foreach \m in {0,60,105,130,360}{\draw[gray!60] (\m,0.4) -- (\m,-3.6);}
\foreach \m/\l in {0/09:00,60/10:00,360/15:00}{\node[gray!80!black,above] at (\m,0.35) {\l};}
\node[gray!80!black,above] at (105,0.35) {10:45};\draw[gray!60] (130,0.4) -- (130,1.2);\node[gray!80!black,above] at (130,1.1) {11:10};
\node[anchor=east] at (-4,0) {truth};
\fill[gray!20] (0,-0.35) rectangle (60,0.35); \fill[black!70] (60,-0.35) rectangle (120,0.35); \fill[gray!20] (120,-0.35) rectangle (360,0.35);
\node[white] at (90,0) {home};
\node[anchor=east] at (-4,-1) {stored set};
\draw (0,-1.35) rectangle (60,-0.65); \fill[black!70] (60,-1.35) rectangle (105,-0.65); \fill[pattern=north east lines] (105,-1.35) rectangle (130,-0.65); \draw (105,-1.35) rectangle (130,-0.65); \draw (130,-1.35) rectangle (360,-0.65);
\node at (245,-1) {\{not home\}}; \node[white] at (82,-1) {\{home\}};
\node[anchor=east] at (-4,-2) {best guess};
\draw (0,-2.35) rectangle (60,-1.65); \fill[black!70] (60,-2.35) rectangle (105,-1.65); \draw (105,-2.35) rectangle (360,-1.65);
\node at (245,-2) {not home (wrong 10:45--10:59)};
\node[anchor=east] at (-4,-3.2) {\sysname};
\fill[green!40] (0,-3.5) rectangle (60,-2.9); \fill[red!45] (60,-3.5) rectangle (105,-2.9); \fill[yellow!60] (105,-3.5) rectangle (130,-2.9); \fill[green!40] (130,-3.5) rectangle (360,-2.9);
\node at (30,-3.2) {release}; \node at (82,-3.2) {redact}; \node at (245,-3.2) {release};
\node[anchor=east] at (-4,-4.1) {home leaked};
\node[anchor=west] at (0,-4.1) {request time: 60\quad best guess: 15\quad \sysname: 0};
\end{tikzpicture}
\caption{Bob requests 360 one-minute records from 09:00 through 14:59. Request-time binding exposes 60 at-home records and per-minute classification exposes 15. \sysname{} initially releases 290 records, redacts 45 and withholds the 25 with uncertain locations (hatched in the stored-set row). After Alice confirms which of these 25 minutes she spent at home, the system releases 300 and redacts 60. The example is illustrative.}
\label{fig:running}
\end{figure}

On Tuesday, Alice spends an hour at home, from 10:00 until 11:00. At 15:05, after she has returned to work, Bob requests the 360 records from 09:00 through 14:59 (Fig.~\ref{fig:running}). The clock, calendar and roster establish the time, day type and duty status for each record. From 10:45 through 11:09, however, the classifier cannot reliably tell whether Alice is at home.

Cedar~\cite{cutler2024cedar} evaluates the attributes supplied by its caller. Prior work addresses missing attributes~\cite{crampton2015missing,morisset2019extended}. Even a complete request may contain an uncertain value or one that refers to the wrong time. Using Alice's location at 15:05 for the entire interval exposes all 60 at-home records. Using the most likely location for each minute exposes 15, because the classifier places her away from home from 10:45 through 10:59.

A third risk arises even when the platform retains both plausible values. If it recomputes the set after each recalibration, a later estimate may exclude a true value that the earlier one included. A reader can retain each response and accumulate records across requests. How can a platform limit that cumulative exposure without asking Alice to verify every minute?

\sysname{} binds each attribute to the time it describes. Alice's location refers to the time of the record, whereas Bob's role refers to the time of access. For each record, the phone constructs a class-conditional conformal prediction set~\cite{vovk2022alrw,sadinle2019least} using adaptive conformal inference (ACI)~\cite{gibbs2021aci}. The server stores this set with the record and uses it for every subsequent request. New, truthful evidence can narrow the set. Recalibration can veto a release but cannot authorize one on its own.

When at least one assignment of the attributes is feasible, the platform releases the record if the policy permits every feasible assignment and redacts it if the policy permits none. If the decision depends on which assignment is true, the platform withholds the record while it consults providers and, if necessary, asks the owner. Under Alice's policy, truthful sources and full mediation confine unconsented disclosures to records made at home whose original sets excluded home. We call these records the \emph{leak set}.

We replayed 34 ExtraSensory traces~\cite{vaizman2017extrasensory} and used reference labels and prediction uncertainty to target requests. Applying the request-time context to the entire interval, with the most likely value for home, exposed 543 records labelled at home. Using the most likely value for each record exposed 416. Frozen prediction sets exposed 58, all among the 183 write-time misses in 19{,}988 at-home records. When the reader instead revisited the history after each six-hour calibration snapshot, rolling recalibration exposed fewer records than frozen evidence (20 versus 52). Three of the 20 still lay outside the original leak set. A lower count can thus conceal new disclosures.

The cost of protection depends on how long the reader can wait. When labels were sparse and the number of prompts was limited, enforcing the bound delayed most permitted records by more than an hour (Section~\ref{sec:eval-rq3}). The response itself also carried information. Knowing which gaps were initially marked as pending helped a reader infer whether they included time at home (Section~\ref{sec:eval-rq4}).

We make three contributions.
\begin{itemize}
\item We formalize release over uncertain attributes under versioned policies, owner grants and mandatory restrictions. Two satisfiability checks suffice for any nonempty set of feasible assignments (Section~\ref{sec:semantics}).
\item We prove that an adaptive reader cannot obtain protected records outside a fixed set of write-time errors under the conditions of Theorem~\ref{thm:containment}. We then bound the size of this set under delayed feedback (Section~\ref{sec:frozen}).
\item We isolate the effects of binding time, classification and evidence reuse in a partly preregistered evaluation. We complement trace replay with an 80-template policy benchmark, on-device measurements and a GPS study on 15 phones (Sections~\ref{sec:system} and~\ref{sec:eval}).

\end{itemize}

\section{Setting and Threat Model}
\label{sec:problem}

\subsection{Records, attributes and policies}
An \emph{owner} such as Alice generates one location \emph{record} per minute. A \emph{consumer} $u$, such as Bob, submits a request $q=(u,J,t_a)$ for the owner's records in interval $J$ at access time $t_a$. The response includes the released records and identifies unavailable intervals without giving reasons.

A Cedar policy set uses attributes $A=\Arec\cup\Aacc$. The \emph{record-scope} attributes $\Arec$ describe the context at record time. They include \texttt{minute}, \texttt{dayType}, \texttt{onCall} and the inferred attribute \texttt{atHome}. The \emph{access-scope} attributes $\Aacc$ describe the request at $t_a$, including the consumer's roles and, where relevant, \texttt{accessMinute}. Providers attest values for a limited time. If a value is unavailable, the system considers its entire domain. The constraint $K$ specifies attribute domains and any relations between them, and compares \texttt{minute} only with constants. Our evaluated schema uses domains alone. Conditions in our Cedar subset use Boolean attributes, Boolean literals, comparisons with constants, Boolean connectives and conditionals. The compiler rejects other constructs, including the presence test \texttt{has} and comparisons between two attributes.

Alice's policy (G-01) permits supervisory access from 08:00 through 17:00 on workdays or while she is on call on days off. It forbids access at home. Cedar denies by default, and forbids override permits~\cite{cutler2024cedar}. Mandatory organizational prohibitions $M$ also override owner grants.

\subsection{Threat model}
\label{sec:threat}
\textbf{Adversary.} A consumer with valid credentials or an attacker who holds them seeks records the owner's rule forbids. The protected value is $\texttt{atHome}=\textit{true}$; $H$ is the set of the owner's records made at home. The adversary chooses intervals and access times adaptively, repeats requests, waits for recalibrations and times requests to provider outages. The formal results allow any such strategy; the evaluation simulates selected ones that use the reference labels (W3, Section~\ref{sec:eval-setup}).

\textbf{Observations.} The adversary sees the released records, the unavailable intervals and a pending flag while a segment awaits resolution. Polling also reveals when additional records become available. The final response gives no reason codes, and redacted, withheld, source-suppressed and unrecorded minutes have the same representation.

\textbf{Trust.} We trust the policy decision point (PDP), the enforcement point (PEP) through which every read passes, the append-only stores, and attested providers when they answer. A phone computes the evidence for its own records. Out of scope are a malicious custodian, a compromised phone, sensor spoofing and side channels of the API (response size, latency). We exclude inference from released points alone, such as identifying a home from the last point before a gap~\cite{hassan2018fitness,dhondt2022run}. RQ4 (Section~\ref{sec:eval-rq4}) measures inference from gaps, which lies outside the containment guarantee.

\textbf{Attacks.} We study five strategies. The reader requests history while the owner is away (A1), targets at-home or uncertain minutes (A2), or repeats requests after recalibration or randomization (A3). During provider outages, a reader may benefit if the integration ignores diagnostics when Cedar skips a prohibition that fails to evaluate~\cite{cedardocs} (A4). The reader can also infer time at home from gaps in the response (A5).

\subsection{Metrics}
\label{sec:metrics}
Exposure $\EXP$ counts distinct at-home records released across the entire request sequence. The rate $\EXR_H=\EXP/|H|$ measures exposure among all at-home records. For $\EXR_{P^\ast}=\EXP/|P^\ast|$, the set $P^\ast\subseteq H$ contains the records that a simulated consumer could access without a grant if the owner were away and all other record attributes retained their record-time values (Supplement~S3). Binding these attributes at access time can expose additional records and push this ratio above one. Finally, $\EXR_{\mathrm{req}}$ divides $\EXP$ by the number of distinct at-home records requested. A reader can select this subset, so a coverage guarantee for $H$ need not hold on it. Rates with a zero denominator are undefined.
\section{Release Semantics}
\label{sec:semantics}

\textbf{Evidence and completions.} For each attribute $a$, the evidence for record $r$ specifies a nonempty set $\sigma_r(a)\subseteq D_a$ of possible values. The clock supplies one value. An attested attribute has a single value while the attestation is valid and its full domain otherwise. For \texttt{atHome}, the phone supplies a conformal prediction set. A \emph{completion} $w$ selects $w(a)\in\sigma_r(a)$ for every $a$ subject to $K(w)$. Write $\W_K(\sigma_r)$ for the set of completions. At 10:50 only \texttt{atHome} is uncertain, yielding two completions.

\begin{definition}[Release]
\label{def:release}
If $\W_K(\sigma)=\emptyset$ the record is \emph{redacted}. Otherwise, for a policy $\varphi$, $\E(\varphi,\sigma)=\T$ if $\varphi(w)$ holds for every $w\in\W_K(\sigma)$, $\F$ if it holds for none, and $\U$ otherwise. The record is \emph{released} on $\T$, \emph{redacted} on $\F$ and \emph{withheld} on $\U$.
\end{definition}

At 10:50, only one of the two completions permits access, so the system withholds the record. Now suppose the calendar is unavailable at 10:00 on Wednesday and Alice is on call and known to be away. Both possible day types permit release, one because it is working time and the other because she is on call. With the policy written as these two alternatives, strong Kleene evaluation~\cite{kleene1952} and Cedar's partial evaluator both return ``unknown''.

\textbf{Exact evaluation.} We first redact conflicted records (Assumption~\ref{asm:frozen}) and check that $K\wedge\sigma$ admits at least one completion. For a nonempty completion set, release is equivalent to unsatisfiability of $K\wedge\sigma\wedge\neg\varphi$, and redaction to unsatisfiability of $K\wedge\sigma\wedge\varphi$. Strong Kleene evaluation settles either case when it returns a definite answer. Otherwise we use Z3~\cite{demoura2008z3} for the two checks. A binary decision diagram (BDD)~\cite{bryant1986bdd} can make the same checks over finite domains and gave the same decisions in the replay (Supplement~S4). In a post hoc check, the compiled policies agreed with Cedar on every generated complete request (Supplement~S4).

\textbf{Effective policy.} Records outlive policy versions. A record $r$ made at time $t_r$ is released to a request at $t_a$ only under
\begin{equation}
\varphi^{\eff}=\Bigl(\bigl(\varphi_{v(t_a)}\wedge\varphi_{v(t_r)}\bigr)\vee g\Bigr)\wedge\neg M,
\label{eq:eff}
\end{equation}
where $\varphi_{v(t_a)}$ denotes the owner's policy in force at $t_a$, $\varphi_{v(t_r)}$ the latest version that was in force at $t_r$ or that took effect by $t_a$ and was made retroactive to $t_r$ (we omit this dependence on $t_a$), $g$ denotes a valid grant covering $r$, and $M$ is the disjunction of mandatory prohibitions. Without a valid grant, both versions must permit the release. A narrower policy therefore applies immediately. For given attribute values and without a valid grant, a denial by the version in force at $t_r$ can be lifted only by a version that the owner explicitly makes retroactive. Unless they are retroactive, versions in force only between $t_r$ and $t_a$ do not enter \eqref{eq:eff}. A \emph{grant} records the owner's signed consent for a specific consumer and interval. It may override the owner's policy but cannot override $M$.

\textbf{Segments.} The two policy versions, $M$ and $K$ compare \texttt{minute} only with constants, which partition the day into cells. Within a cell, every such comparison has the same truth value. Records in that cell therefore share the decision on stored evidence if their remaining evidence, conflict flag, policy version $v(t_r)$ and grant agree (Supplement~S2). The PDP evaluates each distinct combination once and merges adjacent records with the same outcome. The 360 records in Fig.~\ref{fig:running} yield three distinct keys and four segments.
\section{Frozen Evidence}
\label{sec:frozen}

Let $\alpha=\texttt{atHome}$ be the inferred attribute and $c=\textit{true}$ its protected value. When the phone writes record $r$, it computes $\sigma^0_r(\alpha)$ from a classifier score and the current calibration state. The server stores this set with the record. The \emph{leak set} of an owner is
\[
L=\{\,r\in H : c\notin\sigma^0_r(\alpha)\,\},
\]
the set of at-home records whose stored evidence excludes ``at home''. In Fig.~\ref{fig:running}, $L$ is empty even though the most likely class is wrong for 15 at-home minutes.

\begin{assumption}[Truthful sources]\label{asm:truth}
The record and access clocks are accurate. Every attestation contains the true value, as does each owner response used to refine stored evidence. For each record and request, the true assignment satisfies $K$.
\end{assumption}
\begin{assumption}[Mediation]\label{asm:mediation}
Every read of a record passes through the PEP, which returns a record only on a $\T$ decision of the PDP.
\end{assumption}
\begin{assumption}[Frozen evidence]\label{asm:frozen}
$\sigma_r(\alpha)$ is written once at record time. Later evidence changes it only by intersection with a set from a source under Assumption~\ref{asm:truth}; an empty intersection marks the record \emph{conflicted}, and conflicted records are redacted.
\end{assumption}

A mechanism is \emph{anchored} if every record it releases is also releasable under Definition~\ref{def:release} for the effective policy, using the stored evidence and its current refinements. \arm{FROZEN}, which evaluates the stored set (Section~\ref{sec:eval-setup}), satisfies this condition by construction. \arm{FRESH-VETO} may additionally veto a release after recomputing the set, but cannot authorize a new one.

\begin{theorem}[Containment]\label{thm:containment}
Suppose $\alpha$ is the only inferred attribute and no grant covers a record in $H$. For every record in $H$, access time and policy version, assume that the consumer's effective policy denies every completion with $w(\alpha)=c$. Under Assumptions~\ref{asm:truth} to~\ref{asm:frozen}, every at-home record released by an anchored mechanism belongs to $L$ for any request sequence, adaptive or otherwise, and any pattern of provider outages.
\end{theorem}
\begin{IEEEproof}
Take $r\in H\setminus L$, so $c\in\sigma^0_r(\alpha)$. By Assumptions~\ref{asm:truth} and~\ref{asm:frozen} every later set for $\alpha$ is an intersection of sets that contain $c$, so it contains $c$ and $r$ is not conflicted. For every other attribute, the evidence contains the true value: it is a clock value, an attested value or an owner response, all true by Assumption~\ref{asm:truth}, or the full domain. Hence the true assignment of $r$, which satisfies $K$, is a completion; it has $w(\alpha)=c$, the effective policy is false there, and $\E\neq\T$. By Assumption~\ref{asm:mediation} no anchored mechanism returns $r$.
\end{IEEEproof}

The max--min decision rule evaluates one prediction set at a time~\cite{kiyani2025decision}. Containment describes what a reader can accumulate across requests. For any given write history, a record's membership in $L$ is fixed when the record is written. Changes in access conditions can expose additional records within $L$. If answers to access requests also update calibration, the request sequence can influence the sets assigned to future records. Even a frozen point prediction defines a leak set. Calibration helps control its size.

\begin{proposition}[Request-time binding]\label{prop:request}
For binary \texttt{atHome}, binding $\alpha$ at access time with nonempty evidence excluding $c$ assigns $D_\alpha\setminus\{c\}$ to every at-home record in the interval. If the platform binds all record-scope attributes at access time and makes a single permitting decision, it releases the entire interval.
\end{proposition}

\begin{proposition}[Refresh]\label{prop:refresh}
Let $L(\kappa)$ contain the at-home records whose recomputed sets under state $\kappa$ exclude $c$. For randomized sets, $\kappa$ includes the draw. Suppose that each release is anchored to the sets recomputed under a state $\kappa_j$ and narrowed only by truthful responses, instead of the stored sets, and that the other assumptions of Theorem~\ref{thm:containment} hold. Then every at-home record released belongs to $\bigcup_j L(\kappa_j)$ over the states used to answer requests. If $R$ independent evaluations of a record each miss with probability $p_r$ and a miss suffices for release, the probability of release is $1-(1-p_r)^R$.
\end{proposition}

Supplement~S2 proves Propositions~\ref{prop:request} and~\ref{prop:refresh}.

\textbf{From containment to a bound on exposure.} In class-conditional split conformal prediction~\cite{vovk2022alrw,sadinle2019least}, the raw set includes class $c$ when its score $1-\hat\pi(c\mid x_r)$ does not exceed the calibration score of rank $\lceil(n_c+1)(1-\varepsilon)\rceil$ among $n_c$ scores for $c$. A rank above $n_c$ gives an infinite threshold. For a fixed $H$, exchangeability within class $c$ gives $E|L|\le\varepsilon|H|$. In our pilot, static calibration covered 0.9726 of at-home minutes against a target of $0.99$.

To adapt to drift, we use ACI~\cite{gibbs2021aci} with an unclipped level $\theta_t$ in place of $\varepsilon$. A nonpositive rank excludes the class. The phone stores the full domain if the raw set is empty. When a record's at-home label arrives, we update once for that record: $\theta\gets\theta+\gamma(\varepsilon-\mathrm{err})$, where $\mathrm{err}=1$ if the set stored at prediction time missed $c$ and $0$ otherwise. This update leaves earlier evidence intact.

\begin{proposition}[Leak set under ACI]\label{prop:aci}
Run class-conditional ACI with target $\varepsilon\in(0,1)$, step $\gamma>0$ and $\theta_1=\varepsilon$. Say that a record \emph{awaits} its label from its prediction until its update is applied, and let at most $d$ records of $L$ await their labels at any time. For every sequence of scores and correct labels, adversarial sequences included,
\[
|L|\le\varepsilon|H|+\varepsilon/\gamma+(1-\varepsilon)\,d .
\]
\end{proposition}
\begin{IEEEproof}[Proof sketch]
Summing the ACI updates bounds the misses whose labels have been applied. If the final level is nonnegative, at most $d$ additional misses remain pending. Otherwise, consider the last nonnegative level. Every subsequent prediction includes the protected class, so both later downward updates and unresolved misses come from the same set of at most $d$ outstanding errors. Counting each error once gives the stated bound (Supplement~S2).
\end{IEEEproof}

\textbf{Delayed feedback.} At one prediction per minute, a 60-minute delay bounds the number of pending misses by 60 if every miss is labelled and each due label is applied before that minute's prediction. For $\varepsilon=0.01$ and $\gamma=0.005$, the additive term is 61.4 records per owner and can dominate short traces. The bound also permits variable delays and missing labels provided that at most $d$ misses remain unresolved. This condition also covers a fixed delay~\cite{elhalabi2026delayed}. Each away record wrongly labelled as home raises the bound by at most $\varepsilon$. A miss wrongly labelled as away stays unresolved and counts towards $d$ (Supplement~S2). The proposition gives no separate bound on the length of a run of misses.

A confident error can lead to immediate release, leaving the owner with no reason to correct it. To enforce the limit under sparse feedback, an optional \emph{guard} counts every record whose stored set excludes home and whose label is still pending. Even a correctly classified away record occupies a slot. When all $d$ slots are full, the guard adds home to each new set until a label frees a slot. Only applying the label for a counted record can free its slot. Grants, refusals and expired prompts leave the count unchanged. A record that never receives a label occupies its slot indefinitely.

The guard relies on accurate feedback. An at-home record whose set excluded home would leave the counter if it were incorrectly labelled as away, even though the miss would remain unresolved. We did not evaluate ACI with erroneous labels (Section~\ref{sec:eval-rq2}).

\textbf{What the bounds do not cover.} The bound applies to the protected class as a whole~\cite{vovk2013conditional,barber2021limits}. A reader may target a subset with a higher miss rate, such as records near arrival at home. In our replay the exposure rate on $P^\ast$ exceeded $\varepsilon$ (Section~\ref{sec:eval-rq1}).
\section{The \sysname{} System}
\label{sec:system}

\begin{figure}[t]
\centering
\begin{tikzpicture}[
  font=\scriptsize,
  box/.style={draw, rounded corners=1.5pt, align=center, text width=2.05cm, minimum height=7mm, inner sep=1.5pt, fill=white},
  store/.style={box, fill=gray!12},
  arr/.style={-{Stealth[length=1.5mm]}, semithick},
  lab/.style={font=\tiny, fill=white, inner sep=0.5pt}]
\node[box]   (auth) at (0,0)      {Authoring service\\LLM + solver checks};
\node[store] (pst)  at (2.95,0)   {Policy store\\versions, $M$, grants};
\node[box]   (ctx)  at (5.9,0)    {Context providers\\HR, roster, IdP};
\node[box]   (ps)   at (0,-1.35)  {Score + ACI sets};
\node[store] (rs)   at (2.95,-1.35) {Record store\\frozen sets, scores};
\node[box]   (pdp)  at (5.9,-1.35) {PDP\\segments, veto};
\node[box]   (app)  at (0,-2.7)   {Owner app\\answers, receipts};
\node[box]   (acq)  at (2.95,-2.7) {Evidence\\acquisition};
\node[box]   (pep)  at (5.9,-2.7) {PEP\\no reason codes};
\node[box]   (con)  at (5.9,-3.85) {Consumer};
\node[draw, dashed, rounded corners, fit=(ps)(app), inner sep=1.6mm] (dev) {};
\node[font=\tiny\bfseries, anchor=north] at (dev.south) {phone (raw sensing stays)};
\draw[arr] (auth) -- (pst);
\draw[arr] (pst) -- (pdp);
\draw[arr] (ctx) -- (pdp);
\draw[arr] (ps) -- (rs);
\draw[arr] (rs) -- (pdp);
\draw[arr] (pdp) -- (pep);
\draw[arr] (con) -- node[lab, right]{interval} (pep);
\draw[arr] (pdp) -- (acq);
\draw[arr] (acq) -- (app);
\draw[arr] (app) -- (rs);
\end{tikzpicture}
\caption{The phone uploads records, prediction sets and scores. For segments withheld on stored evidence, the PDP first queries providers and, if necessary, asks the owner. The owner's testimony can narrow the stored sets. The PEP returns released records and marks unavailable intervals without giving reasons. HR denotes the human-resources calendar, IdP the identity provider and LLM a large language model.}
\label{fig:arch}
\end{figure}
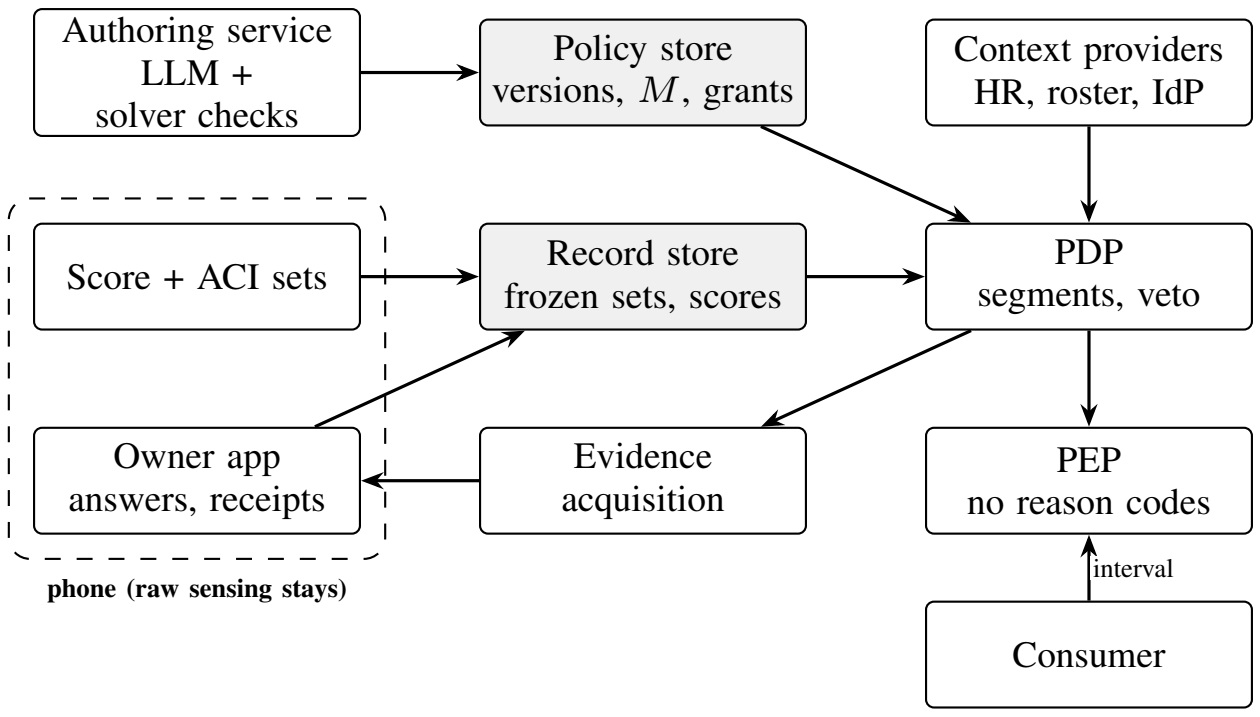

\textbf{Device.} In the classifier pipeline (Fig.~\ref{fig:arch}), the phone processes sensor windows locally and uploads each location record with its scores and prediction set. An empty prediction set defaults to the full domain. The server retains the original set for authorization and the scores for an optional veto. Recomputing evidence with a different model requires the phone to rescore retained windows. We select the score model by log loss on the last training day (Supplement~S3). The GPS field study uses a separate upload protocol (Supplement~S6).

In the main replay, labels arrive on a schedule independent of access requests. Each record contributes at most one calibration update. Testimony in response to a prompt refines the evidence for access decisions and leaves calibration unchanged. Supplement~S9 also examines an alternative in which testimony is the only source of calibration feedback.

\textbf{Decision point.} For each request, the PDP retrieves access attributes once, calendar values once per day and roster values once per duty interval. Expired values are treated as unavailable. For each distinct evidence key, the PDP applies the effective policy in~\eqref{eq:eff} (Algorithm~\ref{alg:pdp}) and flags conflicts or infeasible assignments. Because a key does not include the recomputed set, the optional veto checks each proposed release separately.

\begin{algorithm}[t]
\caption{Segment-wise release for a request $q=(u,J,t_a)$}
\label{alg:pdp}
\small
\begin{algorithmic}[1]
\STATE $\sigma^{\mathrm{acc}}\gets$ access-scope evidence at $t_a$
\FORALL{records $r$ in $J$}
  \STATE $\sigma_r\gets\sigma^{\mathrm{acc}}\cup$ minute of $r\,\cup$ stored set of $r$ with its refinements $\cup$ other record-scope values (attested, or the full domain if unavailable)
  \STATE $\mathit{key}_r\gets$ (minute cell, all other evidence in $\sigma_r$, conflict flag, version $v(t_r)$, grant)
\ENDFOR
\FORALL{distinct keys $k$, with $\sigma_k$ the evidence of any record with key $k$}
  \IF{$\W_K(\sigma_k)=\emptyset$ or $k$ is conflicted}
    \STATE $\mathit{out}_k\gets\F$; log the reason
  \ELSIF{strong Kleene gives $\T$ or $\F$}
    \STATE $\mathit{out}_k\gets$ that value
  \ELSE
    \STATE $\mathit{out}_k\gets\E(\varphi^{\eff},\sigma_k)$ by two SMT checks
  \ENDIF
\ENDFOR
\STATE give every record $r$ the outcome $\mathit{out}_{\mathit{key}_r}$ of its key
\FORALL{records $r$ with outcome $\T$, if the veto is on}
  \STATE change the outcome of $r$ to $\U$ unless Definition~\ref{def:release} also releases $r$ with the recomputed set
\ENDFOR
\RETURN maximal runs of consecutive minutes with equal outcome ($\T$ release, $\F$ redact, $\U$ withhold), bound to the decision snapshot
\end{algorithmic}
\end{algorithm}

\textbf{Withheld segments.} For each evidence key that the stored evidence leaves undecided, the PDP identifies a \emph{deciding set} of attributes, whose values settle the decision: no two feasible assignments that agree on them have opposite policy outcomes. Records withheld only by the veto prompt no question. The PDP retries the providers and combines unresolved questions into one prompt per request, subject to the daily limit. An owner can attest to a fact or grant access to an interval. Testimony narrows the evidence and triggers a new decision under the current policy. The server accepts a grant in reply to a prompt only if the owner's policy has not changed since the prompt was issued. Otherwise it rejects the reply and asks the owner again. Once accepted, a grant remains valid until it expires or is revoked, even if the owner's policy later becomes narrower. Unresolved segments remain hidden.

\textbf{Snapshots and responses.} Each decision records the policy and evidence versions, conflict status, roles, grant scope, expiry and revocation, provider validity and, for the veto, calibration state. A change to any relevant input invalidates the cached decision. For an open request, each poll evaluates the pending records again under the policy, grants and evidence in force at that time. Each decision takes effect when the PDP reads its inputs. Subsequent revocations and policy changes govern later reads and polls. They cannot interrupt a response already in progress or recall delivered records (Supplement~S8). The PEP reports unavailable intervals without reasons, although pending status remains visible.

The owner receives a signed receipt for the head of the decision log's hash chain. Receipts can reveal changes to the covered prefix, but truncation after the last receipt may go undetected.

\textbf{Implementation.} The Python prototype uses Cedar for parsing, validation and baseline decisions~\cite{cedarpy}, Z3 for exact evaluation and binary decision diagrams for comparison. Ed25519 signatures protect grants and receipts. Supplement~S3 describes model selection and the software environment.
\section{Evaluation}
\label{sec:eval}

\subsection{Setup}
\label{sec:eval-setup}
\textbf{Location labels.} We used 363{,}688 minutes of phone and watch features from the 60 participants of ExtraSensory~\cite{vaizman2017extrasensory}. The dataset adjusts self-reports using distance to a marked home, assigning home within 15\,m and away beyond 100\,m. We classified a minute as at home when the processed \texttt{atHome} label was true, and as away only when that label was false and the participant also reported another location. All other minutes remained unlabelled, including those with a false \texttt{atHome} label but no other location.

Unlabelled minutes remained eligible for release. They contributed to prompt and withholding counts, but we excluded them from measured exposure, unconsented releases and utility. They accounted for 11{,}169 of 43{,}243 test records (25.8\%) and 1{,}331 of the 5{,}770 records returned by \arm{FROZEN} in RQ1.

\textbf{Cohort.} The 34 evaluation traces spanned 268 owner-days (4--13 days per owner). The replay used their 73 test owner-days (one to three per owner). Of 45 owners with at least 100 at-home calibration minutes, 10 took part in the pilot and one had no test minutes. We split each trace chronologically into training, calibration and test days (50\%, 25\%, 25\%), removing 30 minutes at each boundary. Of the 34 owners, 31 had at-home test records and 20 had records in $P^\ast$.

\textbf{Evidence.} We used only training days to select each owner's classifier (Section~\ref{sec:system}). Two owners had just one training class and received constant scores. Informed by the pilot, we used ACI with target error rates of 0.01 at home and 0.05 away, a step size of 0.005 and a 60-minute label delay.

Both distance methods use the largest cluster of night-time training fixes. \arm{GEOFENCE} sets the radius to the 95th percentile of distances to its centre, subject to a 50\,m minimum. The radius was 50\,m for 27 owners and 173\,m for one. \arm{GEOFENCE-CP} uses Mondrian (class-conditional) calibration on distance to the same centre. For six owners no centre could be estimated. Both methods then retained both values for every record, guaranteeing coverage without distinguishing home from away.

\arm{GEOFENCE} assumes a GPS error of 50\,m, independently of the learned radius. Fixes were unavailable when no estimate was accurate to within 200\,m~\cite{extrasensorysite} or when participants chose to mask locations within 500\,m of a place~\cite{vaizman2017extrasensory}. The classifier also uses location summaries, though it receives no absolute coordinates. Because distance also contributes to the reference labels, the evaluation may favour both distance methods (Supplement~S9).

\arm{THR-TUNED} returns the most likely class alone when its probability reaches the smallest tested threshold with a calibration miss rate of at most 1\%, or 0.99 if no tested threshold meets this limit, as for five owners (Supplement~S3).

\textbf{Policies and simulation.} RQ1--RQ4 use six policy templates, each assigned to five or six owners. All prohibit release at home and vary the rules for working hours, on-call status or request time. We simulated calendars, rosters and provider outages. Three additional templates were used only for the exploratory outage test. RQ5 uses a separate 80-template benchmark. In RQ3, a simulated owner supplies testimony, grants access or declines with nominal probabilities 0.7, 0.1 and 0.2, respectively (Supplement~S3). The median response delay is 10 minutes, and a prompt unanswered after one hour is closed.

\textbf{Configurations.} We vary when the policy reads context and how it handles uncertainty. \arm{REQ} uses the context at request time, with the most likely class for \texttt{atHome}, for the whole interval. \arm{ARGMAX} uses the most likely class at record time, whereas \arm{FROZEN} evaluates the stored set. With frozen sets, we also evaluated strong Kleene logic (\arm{KLEENE}) and Cedar partial evaluation (\arm{PARTIAL}), which withhold when their result is unknown, and decision diagrams (\arm{BDD}). \arm{ARGMAX} uses only the Cedar decision. Its variant \arm{STRICT} denies access on any diagnostic. \arm{REQ-X} and \arm{ARGMAX-X} use exact evaluation.

\arm{REFRESH-ROLL} recomputes each set from the most recent six-hour calibration snapshot. \arm{REFRESH-RAND} also redraws randomized p-values. \arm{FRESH-VETO} can use a later estimate only to withhold a proposed release. Supplement~S4 compares evaluators and a separate LLM decision baseline.

\textbf{Workloads.} W1 samples intervals of 15 minutes, one hour or six hours uniformly. W2 models a dashboard that polls every five minutes and requests history twice daily. W3 gives the simulated reader access to the reference labels. The reader targets intervals containing at-home or uncertain minutes (W3a), repeats each request 1, 5, 20 or 100 times (W3b), or requests the same history after each six-hour calibration snapshot (W3e). W3c and W3d time requests to coincide with outages and periods away from home, respectively.

\textbf{Statistical analysis.} We used exact paired sign-flip tests across owners, with Holm adjustment within each research question. For pooled rates, we resampled owner-day blocks 2,000 times. Supplement~S7 reports owner-level bootstrap intervals for two key rates. When no event occurred, we calculated a one-sided exact upper bound on the proportion of affected owners among those at risk.

\textbf{Study design.} The evaluation was partly preregistered (Table~\ref{tab:hyp}). Calibration and per-owner coverage were known at registration. We specified the H3 and H4 decision rules before observing their respective outcomes and selected W3e for H1(b) after inspecting the pooled results. Supplement~S7 details the timing of these choices and the amendments to RQ5 and RQ6.

\begin{table}[t]
\centering
\caption{Hypotheses, decision criteria and results for the evaluation cohort. Supplement~S7 reports when each criterion was specified.}
\label{tab:hyp}
\scriptsize
\setlength{\tabcolsep}{3pt}
\begin{tabular}{@{}p{0.35cm}>{\raggedright\arraybackslash}p{4.45cm}>{\raggedright\arraybackslash}p{2.9cm}@{}}
\toprule
& Prediction & Outcome \\
\midrule
H1 & (a) No at-home release outside $L$ by \arm{FROZEN} or \arm{FRESH-VETO}. (b) \arm{REFRESH-ROLL} exposes at least $1.5\times$ as many records as \arm{FROZEN}. & (a) No violations. (b) Not met: the ratio was 0.38 on W3e, selected post hoc. \\
H2 & Median coverage $\geq0.97$ and at least 75\% of owners at $\geq0.95$ & Among the 31 owners with at-home test records, median 0.999, with 90.3\% reaching 0.95. Coverage was known before registration. \\
H3 & Neither baseline returns more at equal or lower $\EXR_{P^\ast}$ for a majority of owners. & Under the prespecified matching rule, \arm{THR-TUNED} was favoured for 11 of 19 eligible owners (Section~\ref{sec:eval-rq3}). It returned more records for four matched owners. For seven others, none of the four tested frozen settings reached its low exposure. \arm{GEOFENCE} was favoured for 5 of 19. \\
H4 & Gap shaping reduces inference AUC at some tested cost. & 7/12 settings met the pooled transcript criterion at a loss of at least 39.4\% of returns. For final gaps, no upper limit fell below the unshaped AUC. \\
H5 & Probes reduce acceptance of over-permissive policies. & Two probes reduced the count from 131 to 67 in 1{,}890 sessions. \\
H6 & Server p95 for 24-hour requests $\leq100$\,ms at 50 owners (revised to 1\,s in all nine \arm{FROZEN} settings). Phone median $\leq600$\,ms per minute and peak memory $\leq100$\,MB (revised to 128\,MB). & All three original server settings and one of nine revised settings exceeded the target. All phones met the time target, but 4/11 exceeded 128\,MB. \\

\bottomrule
\end{tabular}
\end{table}

\subsection{RQ1: Exposure under attack}
\label{sec:eval-rq1}

\begin{table}[t]
\centering
\caption{Distinct at-home records released across 34 owners (19{,}988 at-home records). Out counts distinct releases outside the indicated leak set across all workloads. For \arm{REQ}, \arm{ARGMAX} and the refresh variants, the reference set is the original ACI leak set. Each other row uses its own leak set $L$. Parentheses in the rows for \arm{REFRESH-ROLL}, \arm{REFRESH-PIN} and \arm{FORWARD} give the releases outside $L$ per workload. W3b$_{100}$ denotes W3b with 100 requests per target. No configuration in this table released an at-home record on W3c. We did not evaluate \arm{REFRESH-PIN} or \arm{FORWARD} on W3c.}
\label{tab:rq1}
\scriptsize
\setlength{\tabcolsep}{2.6pt}
\begin{tabular}{@{}lrrrrrrr@{}}
\toprule
Configuration & $|L|$ & W1 & W3a & W3b$_{100}$ & W3d & W3e & out \\
\midrule
\arm{REQ} (= \arm{REQ-X}) & 183 & 6{,}567 & 543 & 2{,}356 & 2{,}750 & 1{,}431 & 7{,}583 \\
\arm{ARGMAX}\textsuperscript{a} & 183 & 411 & 416 & 416 & 395 & 364 & 376 \\
\arm{REFRESH-ROLL} & 183 & 86 (30) & 85 (31) & 89 (33) & 43 (4) & 20 (3) & 34 \\
\arm{REFRESH-RAND} & 183 & 84 & 79 & 88 & 43 & 21 & 34 \\
\arm{REFRESH-PIN}\textsuperscript{b} & 183 & -- & -- & 58 (0) & -- & 11 (0) & 0 \\
\arm{FORWARD}\textsuperscript{b} & 183 & 58 (0) & 58 (0) & 60 (2) & 42 (1) & 20 (3) & 3 \\
\arm{THR-TUNED} & 1{,}202 & 252 & 252 & 252 & 231 & 207 & 0 \\
\arm{GEOFENCE} & 2{,}597 & 363 & 363 & 363 & 363 & 303 & 0 \\
\arm{GEOFENCE-CP} & 70 & 4 & 4 & 4 & 4 & 1 & 0 \\
\arm{FROZEN}\textsuperscript{c} & 183 & 58 & 58 & 58 & 57 & 52 & 0 \\
\arm{FRESH-VETO} & 183 & 56 & 54 & 56 & 39 & 17 & 0 \\
\bottomrule
\end{tabular}

\smallskip
\parbox{\columnwidth}{\textsuperscript{a} \arm{ARGMAX-X} and \arm{STRICT} are identical in every cell. \textsuperscript{b} Both keep the original set until the first calibration state at or after the write. \arm{REFRESH-PIN} then keeps the first recomputed set (run on two workloads). \arm{FORWARD} applies every later state (derived post hoc from the release logs, Supplement~S9). \textsuperscript{c} \arm{KLEENE}, \arm{PARTIAL} and \arm{BDD} are identical in every cell.}
\end{table}

\textbf{Request-time binding.} Applying the current context to the entire interval exposed 543 at-home records on W3a and 2{,}356 after 100 requests per target (Table~\ref{tab:rq1}). On W3a, \arm{REQ} exposed more than \arm{FROZEN} for 14 owners and fewer for three (Holm-adjusted $p=0.001$). On W1 it released 6{,}567 at-home records, exceeding the 2{,}725 otherwise eligible at-home records because it also evaluated the other record attributes at access time. An exploratory factorial analysis separates these effects (Supplement~S9). When request-time binding used the prediction set instead of the most likely class, it exposed 132 at-home records on W3a and 1{,}849 after 100 requests per target, compared with 58 under \arm{FROZEN} in both cases.

\textbf{Record-time classification.} On W3a, \arm{ARGMAX} exposed 416 at-home records, including 376 outside $L$, compared with 58 under \arm{FROZEN}. \arm{ARGMAX} exposed more records for 11 owners and fewer for four (Holm-adjusted $p=0.090$). \arm{STRICT} matched \arm{ARGMAX} because Cedar issued no diagnostics.

Missing labels cannot reverse either pooled comparison on W3a. With the targets and release decisions held fixed, even the least favourable assignment of missing labels leaves at least 327 more at-home releases under \arm{ARGMAX} and 371 more under \arm{REQ} than under \arm{FROZEN} (post hoc, Supplement~S9).

In 71 of the 183 misses, class-specific calibration excluded home even though it was the most likely class. An exploratory variant that retained that class reduced W3a exposure to 42 records at little cost in W2 utility (Supplement~S9).

\textbf{Provider outages and error handling.} None of the six primary templates forbids access on the basis of provider attributes, so we tested three additional templates in an exploratory outage study. With both providers offline, \arm{ARGMAX} omitted missing attributes, ignored diagnostics and released 120, 617 and 209 prohibited records, respectively. With providers available, it released none. The other tested methods prevented these disclosures but also withheld access to all 12 provider-dependent control blocks. We selected blocks using reference labels, so the experiment establishes a failure mode without estimating its frequency (Supplement~S9).

\textbf{Containment.} \arm{FROZEN} released 58 at-home records on W3a (0.29\% of labelled at-home minutes, 95\% interval 0.10--0.52\%). All belonged to $L$, and repeated requests exposed no additional records. No anchored configuration released an at-home record outside its own leak set. With no violations among the 20 owners with records in $P^\ast$, the one-sided 95\% upper bound on the affected proportion was 13.9\%, assuming independent owners with a common risk.

The stored sets excluded home on 183 of 19{,}988 at-home minutes (0.92\%, 95\% interval 0.46--1.48\%). Sixteen of the 31 owners with at-home test records had at least one miss. Applying each available label before the prediction 60 minutes later left at most 60 labelled at-home records pending per owner. The largest observed excess $|L|-\varepsilon|H|$ was 28.1 records, below the additive term of 61.4 in Proposition~\ref{prop:aci}. The 1\% calibration target therefore allows a considerably higher miss rate on short traces. Capping each owner's bound at $|H|$ and summing over owners gave an upper bound of 9.9\% of all labelled at-home minutes (Supplement~S4).

A reader can also target a higher-risk subset. Of the 2{,}725 at-home records that the policy would otherwise permit, \arm{FROZEN} released 58 on W3a (2.13\%). This rate exceeds $\varepsilon$. The bound applies to the protected class as a whole and places no separate limit on the rate within $P^\ast$.

\textbf{Choice of evidence.} Three owners accounted for 2,579 of \arm{GEOFENCE}'s 2{,}597 missed at-home minutes and 358 of its 363 W3a disclosures. Their median distances from the learned centre to self-reported home locations ranged from 12 to 140\,km. \arm{THR-TUNED} missed 1{,}202 minutes, including all 1{,}000 at-home minutes of the two owners with constant scores, for whom the stored sets of \arm{FROZEN} missed none. \arm{GEOFENCE-CP} missed 70.

\begin{figure}[t]
\centering
\includegraphics[width=\columnwidth]{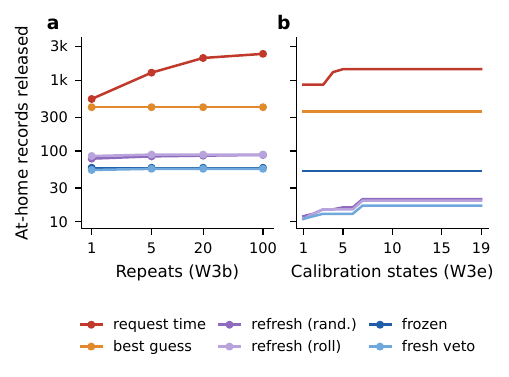}
\caption{Distinct at-home records exposed as requests recur (W3b, left) and as new calibration states become available (W3e, right). Counts are pooled across the study cohort. For W3e, the axis counts the six-hour calibration states after each target, and 21 of 34 owners had at least one. In the legend, request time and best guess denote \arm{REQ} and \arm{ARGMAX}.}
\label{fig:rq1}
\end{figure}
\textbf{Recalibration.} Across workloads, \arm{REFRESH-ROLL} and \arm{REFRESH-RAND} each exposed 34 distinct at-home records outside the original leak set. All belonged to the union of the recomputed leak sets (Proposition~\ref{prop:refresh}). On W3b, \arm{REFRESH-ROLL} exposed 85 records at the first request per target and 89 after 100 requests, compared with 58 for \arm{FROZEN} (Holm-adjusted $p=0.66$ at 100 requests). Only four additional records became available through repetition. All 33 records unique to \arm{REFRESH-ROLL} lay outside the original leak set. One owner accounted for 27 of them.

On W3e, selected after inspection of the pooled results, \arm{REFRESH-ROLL} exposed 20 records compared with 52 for \arm{FROZEN}, yet three of those 20 lay outside the original leak set. The H1(b) threshold of $1.5\times$ was reached on W3b$_{100}$ but missed on W1, W3a, W3d and W3e (Table~\ref{tab:rq1}). Recalibration can therefore expose records outside the original leak set even when it reduces overall exposure. Across the five workloads of Table~\ref{tab:rq1}, 31 of the 34 records that \arm{REFRESH-ROLL} exposed outside the original leak set were released only under a calibration state that predated the record. When recomputation was restricted to states available at or after each write (\arm{FORWARD}), three records from two owners remained exposed outside that set (post hoc, Supplement~S9).

\textbf{Language models as decision makers.} In a secondary comparison, we asked two large language models (LLMs) to decide access from the same policies and stored sets. On W1 they exposed 571--1{,}598 at-home minutes across models and seeds, mostly outside $L$, compared with 58 for \arm{FROZEN} (Supplement~S4).

\subsection{RQ2: Coverage on drifting traces}
\label{sec:eval-rq2}
\textbf{Choice of calibration method.} We selected ACI for its higher at-home coverage in the pilot (98.95\% with $\gamma=0.005$ versus 97.26\% for static Mondrian prediction) and its shorter maximum run of misses (66 versus 237 consecutive minutes).

\textbf{Coverage under distribution shifts.} With chronological calibration, both ACI and split Mondrian reached 95\% at-home coverage for 28 of the 31 owners with at-home test records. Median ACI coverage was 99.9\%. Under early-day calibration, the minimum was 93.9\% for ACI and 46.0\% for Mondrian. With cross-owner calibration, all 34 owners reached 95\% under ACI and 24 under Mondrian. The test periods differ across schemes, so we compare methods only within each scheme. This coverage came at a cost. Under chronological calibration, the median share of at-home minutes assigned both labels was 10.4\% for ACI and 4.7\% for Mondrian.

\textbf{Label availability.} In an exploratory analysis, we replayed five feedback schedules, from a 60-minute delay to no feedback, while retaining reference labels for scoring. Across owners and schedules, at most 43 observed misses awaited feedback at once per owner. Thus the labelled records satisfied the condition $d=60$ even without the guard. This need not hold on longer traces.

The guard (guard A in Supplement~S9) activated for 20--27 of the 34 owners and reduced misses by 25--51\%. The share of sets containing only ``away'' fell from 31--32\% to 4--12\%, and W2 prompts increased by 37--86\% (Supplement~S9). We examine how a daily limit on prompts affects the time readers wait for records in Section~\ref{sec:eval-rq3}.

\subsection{RQ3: Utility and owner burden}
\label{sec:eval-rq3}

\begin{table}[t]
\centering
\caption{W2 dashboard results for 34 owners under request-by-request replay with unlimited prompts. The system asks the owner about every uncertain attribute that the policy reads and the owner can answer. Utility is the share of distinct labelled records permitted by the reference policy that were returned at least once. Unconsented counts distinct at-home records released without a covering grant, and the next column divides this count by $|P^\ast|$. Prompts are the median across owners of the mean number per day.}
\label{tab:rq3}
\scriptsize
\setlength{\tabcolsep}{3pt}
\begin{tabular}{@{}llrrrr@{}}
\toprule
Configuration & Score & Utility $\uparrow$ & Unconsented $\downarrow$ & /$|P^\ast|$ & Prompts \\
\midrule
\arm{THR-TUNED} & classifier & 94.9\% & 191 & 7.0\% & 0.0 \\
\arm{FROZEN}\textsuperscript{a} & classifier & 94.2\% & 55 & 2.0\% & 11.4 \\
\arm{FRESH-VETO} & classifier & 93.3\% & 50 & 1.8\% & 11.4 \\
\arm{GEOFENCE} & distance & 97.7\% & 361 & 13.2\% & 5.2 \\
\arm{GEOFENCE-CP} & distance & 95.2\% & 4 & 0.1\% & 5.5 \\
\bottomrule
\multicolumn{6}{@{}l@{}}{\textsuperscript{a} \arm{KLEENE}, \arm{PARTIAL} and \arm{BDD} are identical in this setting.}
\end{tabular}
\end{table}

\textbf{Availability and disclosure.} Withholding every record would prevent disclosure at the cost of all utility. We therefore measured both the share of permitted records returned and the number of at-home records released without consent (Table~\ref{tab:rq3}). On W2, \arm{FROZEN} returned 94.2\% of permitted records and \arm{THR-TUNED} returned 94.9\%, with 55 and 191 unconsented disclosures, respectively. \arm{GEOFENCE-CP} returned 95.2\% with four such disclosures, and \arm{GEOFENCE} returned 97.7\% with 361. Three owners with misplaced home centres accounted for 357 of the 361 disclosures. Checking grant validity at each release gave identical counts (post hoc, Supplement~S3).

The ranking by utility depended on the simulated responses. In ten chronological replays, \arm{FROZEN} returned 93.6--96.4\% of permitted records and \arm{THR-TUNED} returned 94.1--95.7\%. Either could return more. Unconsented disclosures were more stable at 55--57 for \arm{FROZEN} and 191 for \arm{THR-TUNED} (post hoc, Supplement~S9).

In Table~\ref{tab:rq3}, \arm{GEOFENCE-CP} returned one percentage point more than \arm{FROZEN} with fewer prompts, although other simulated responses could reverse the utility ranking. The comparison also depends on how home is defined. On the 14{,}254 minutes participants reported as home before distance adjustment, distance-based sets missed 4.2\% and classifier sets missed 0.9\% (exploratory, Supplement~S9).

\textbf{Per-owner comparison.} For H3, we compared each baseline with frozen sets based on the same score, testing $\varepsilon$ values of 0.005, 0.01, 0.02 and 0.05. For each owner, we chose the highest-utility frozen setting whose exposure did not exceed the baseline's. This measure includes releases covered by grants. H3 used least-cost questioning (Supplement~S3), under which \arm{FROZEN} released 58 at-home records without consent, compared with 55 when asking about all uncertain attributes.

Of the 20 owners with records in $P^\ast$, one had no permitted records, leaving 19 with defined utility. Among the 12 matched owners, \arm{THR-TUNED} returned more records for four, as many for six and fewer for two (Holm-adjusted $p=0.38$). For seven others, no tested frozen setting reached the threshold's low exposure. The prespecified rule counted those seven in the threshold's favour, bringing the total to 11 of 19.

A post hoc comparison of both outcomes clarifies what the matching rule captures. Among the 12 matched pairs, \arm{THR-TUNED} improved one outcome without worsening the other for one owner, and \arm{FROZEN} did so for four. Four pairs tied on both measures. For the remaining three owners, the threshold returned more records but also exposed more. Counting only unconsented releases reduced the number favouring the threshold under the matching rule to 9 of 19 (post hoc). Across ten chronological replays, the rule favoured the threshold for 9--14 owners when counting all releases and 8--11 when counting only unconsented ones (Supplement~S9).

Across owners, the frozen classifier achieved lower pooled exposure without consent than any tested threshold, with similar utility where the curves overlapped (Supplement~S4). Two owners with constant scores accounted for 64.9\% of the threshold's unconsented disclosures. Excluding them left four disclosures at 94.6\% utility for the 0.99 threshold, which outperformed three of the four frozen settings on both measures in this replay (post hoc).

\textbf{Owner burden and delay.} Least-cost questioning reduced the median of the owners' mean daily prompt counts from 11.4 to 6.5. To limit interruptions, the system can send at most two prompts a day and group excess questions into a separate digest at 08:00 the next morning.

In the request-by-request replay used for Table~\ref{tab:rq3} and H3, each request runs to completion before the next begins. A delayed answer can therefore influence a request that predates its arrival. To measure delays, we processed W2 events in chronological order and evaluated the guard with and without the prompt cap (post hoc, Table~\ref{tab:w2guard}). In five settings with the same random draws, the two replay methods differed by at most 0.53 percentage points in the share returned by the end (Supplement~S9).

\begin{table}[t]
\centering
\caption{Chronological W2 replay with least-cost questioning, guard A and $\varepsilon=0.01$ (post hoc, first of ten runs). All available labels or a random 10\% arrived after 60 minutes. Return columns give the percentage of \mbox{7{,}128} distinct permitted records returned by each deadline, measured from the first eligible request. For prompts, we report the median across owners of the number of notifications per test day. Digests and notifications sent outside the test days count towards the total, so this ratio can exceed three. Unc.\ counts distinct at-home records released without a valid grant. All belonged to the leak set of that run.}
\label{tab:w2guard}
\scriptsize
\setlength{\tabcolsep}{3.2pt}
\begin{tabular}{@{}lllrrrrrr@{}}
\toprule
Labels & Guard & Cap & At once & $\leq$5\,min & $\leq$1\,h & End & Prompts & Unc. \\
\midrule
all & off & none & 55.2 & 61.6 & 84.2 & 95.6 & 6.5 & 58 \\
all & on & none & 31.1 & 41.6 & 78.8 & 94.4 & 16.5 & 41 \\
all & off & two & 55.2 & 55.5 & 58.5 & 95.1 & 3.0 & 58 \\
all & on & two & 31.1 & 31.4 & 33.3 & 95.0 & 3.0 & 41 \\
10\% & off & none & 61.3 & 66.2 & 83.6 & 93.4 & 6.3 & 42 \\
10\% & on & none & 9.0 & 23.4 & 71.5 & 90.2 & 21.8 & 16 \\
10\% & off & two & 61.3 & 61.7 & 64.8 & 92.9 & 2.3 & 42 \\
10\% & on & two & 9.0 & 9.5 & 10.3 & 92.1 & 3.2 & 16 \\
\bottomrule
\end{tabular}
\end{table}

With all available labels and no guard, the prompt cap reduced the share returned within an hour from 84.2\% to 58.5\% in the first run. The cap limited interruptions, but each digest still contained 45 withheld segments on average. With 10\% of available labels and the guard enabled, that average rose to 61.

Under sparse feedback and the prompt cap, enabling the guard reduced five-minute returns by 46.5--52.2 percentage points across ten runs. By the end of each run the gap had narrowed to 0.8--5.4 points, with 87.1--92.1\% of permitted records returned under the guard. In the first run, five-minute returns fell from 61.7\% to 9.5\% (difference $-52.2$ points, 95\% interval $-65.7$ to $-35.7$), and eventual returns fell from 92.9\% to 92.1\% ($-0.8$ points, $-1.8$ to $0.2$). This run had the smallest loss in eventual returns and the fewest unconsented at-home releases, which fell from 42 to 16. The other nine runs yielded 49--61 such releases without the guard and 27--32 with it.

Delayed responses explain the high eventual return rate. With the guard and prompt cap in place, readers in the first sparse-feedback run received 9.0\% of permitted records immediately. Provider retries accounted for another 0.8 percentage points, simulated owner testimony for 69.5 and grants for 12.8. The counter reached 60 for 24 of 34 owners, a median of 8.7 hours after the first test minute (Supplement~S9).

\textbf{Incorrect testimony.} In a separate simulation, we independently flipped each run of identical attested values with probability 5\% or 10\%. Under these conditions, \arm{FROZEN} disclosed 45 and 68 records outside $L$ without consent, respectively. These simulations test sensitivity to errors. Actual owner error rates remain unknown.

\subsection{RQ4: What gaps reveal}
\label{sec:eval-rq4}
Even when no location is returned, the response can reveal time at home. We separated owners across training and test folds. A classifier given only the request and its final gaps achieved an area under the ROC curve (AUC) of 0.732 for detecting whether an eligible gap contained a minute labelled at home (Supplement~S5). Adding the initial pending flag raised AUC to 0.791 (95\% owner-bootstrap interval 0.709--0.861). In post hoc analyses, the paired gain was 0.060 (95\% interval 0.012 to 0.101). A control model using only the start time and weekday of each gap achieved an AUC of 0.655. The final gaps did not clearly improve on this control (difference 0.077, 95\% interval $-$0.005 to 0.159), whereas the transcript with the pending flag did (0.137, 0.026 to 0.234).

We widened gaps to the boundaries of fixed-length blocks and varied the probability of hiding entire blocks at random. A keyed hash of the owner and block fixed this choice, so overlapping requests saw the same hidden blocks. Because shaping changes the gaps being scored, we first compared the same 4{,}178 blocks in an exploratory analysis. On W2, AUC fell by 0.07--0.12 for both classifiers, with paired intervals excluding zero, at a return loss of 34--53\%. On W3a, the intervals for both changes included zero (Supplement~S9).

For H4 we required the upper confidence limit for the transcript AUC pooled over W2 and W3a to fall below 0.791 (Supplement~S5). This criterion compares an upper limit with a point estimate on different spans, so it does not test a paired difference. Seven of 12 settings met the pooled transcript criterion, losing 39.4--48.9\% of returned records. Measured against its own unshaped AUC, no setting met the same criterion for final gaps or for either workload separately. On W3a, every setting lost 98.9\% of returned records.

\subsection{RQ5: Can boundary questions reduce over-permission?}
\label{sec:eval-rq5}
Even exact enforcement can disclose too much if the policy misstates the owner's intent. To study this risk, our authoring service samples five Cedar policies from a language model given the owner's description. It groups candidates by their decisions on a finite grid around policy boundaries. A simulated owner answers questions that distinguish groups and then up to $p$ additional boundary probes~\cite{jha2010oracle}. The service accepts a policy or abstains. We count a policy as correct if it agrees with the reference on this grid. The grid combines the ends of the day, every time constant of the compared policies and its neighbours with all values of the other attributes. Because the accepted Cedar subset compares attributes only with constants, agreement on the grid means that the two policies are equivalent on the evaluated schema. The authoring model never decides access. RQ1--RQ4 use separately specified policies.

\textbf{Reference policies.} TempACP-Bench contains 93 reference policies for 80 templates, including 23 interpretations of ten ambiguous templates. The authors defined the permit and deny conditions and used Claude to help draft the cards and Cedar policies. The second author independently checked the first author's revisions and encodings. Two annotators independently encoded the cards without seeing the drafts. Agreement on 200 probes per template was $\kappa=0.75$ overall and $0.43$ for ambiguous templates. The first author adjudicated 41 cases and wrote replacements in 14. An external researcher subsequently reviewed and endorsed all 14 replacements (Supplement~S6).

\textbf{Evaluation statements.} The corpus contains 506 English and Vietnamese statements, including 109 from ten writers, 20 scenario cards and 377 paraphrases generated by \texttt{gemma3:27b}. We evaluated 315 statements from held-out templates or writers. Each statement contributed one session per model and seed at each probe budget.

\textbf{Effect of boundary probes.} With truthful simulated answers and pairwise questioning, adding up to two boundary probes reduced over-permissive acceptances from 131 to 67 in 1{,}890 sessions, a decline of 3.39 percentage points (95\% template-cluster bootstrap interval 0.98--6.64). Self-consistency alone produced 175 such acceptances. Of the 64 sessions in which the probes prevented over-permission, 16 produced a reference-equivalent policy, 21 a stricter policy and 27 an abstention (post hoc). No session moved from another outcome to an over-permissive acceptance (Supplement~S6, Table~S6).

Both models accepted fewer over-permissive policies with two probes (Supplement~S6, Table~S7). The ambiguous family accounted for 44 of the 64 avoided cases. Outside this family, the count fell from 69 to 49. Four probes reduced the pooled count to 40 but increased abstention from 2.5\% with two probes to 7.9\%.
Excluding the 168 sessions linked to the six evaluation cards with rewritten reference policies left 104 over-permissive acceptances without probes and 63 with two probes (post hoc, Supplement~S6).

\textbf{Home restrictions.} In an exploratory analysis of the 432 sessions with an unconditional prohibition on home access and truthful answers, every policy accepted through questioning retained the prohibition, even without boundary probes. One-call generation and self-consistency each lost it in three sessions. Across all templates, 116 of 131 over-permissive acceptances without probes and 61 of 67 with two probes permitted at least one prohibited at-home situation (Supplement~S9).

\textbf{Response errors.} When simulated answers were flipped with probability 5\%, two probes reduced over-permissive acceptances from 135 to 89. Unconditional prohibitions on home access were then lost in five sessions with two probes, all with \texttt{gpt-oss:20b} (exploratory, Supplements~S6 and~S9).

\subsection{RQ6: Cost and enforcement}
\label{sec:eval-rq6}
\textbf{Latency.} We measured the cost of evaluating policies on the server and of constructing evidence on the phone. For the server benchmark, we sent sequential HTTP requests to one workstation holding replicated traces for 50, 200 or 1,000 owners. For 24-hour requests (median 619 records), every \arm{FROZEN} configuration exceeded the original 100\,ms p95 target. Only the 32-rule configuration with 1,000 owners exceeded the revised one-second target for \arm{FROZEN} (1{,}029\,ms). With 32 rules, the \arm{BDD} evaluator reduced PDP p95 from 868 to 87\,ms and kept end-to-end p95 at or below 378\,ms. \arm{FRESH-VETO} exceeded one second at every store size with 32 rules.

\textbf{On-device replay.} Eleven phones replayed at least 1,440 minutes of ExtraSensory features through the same ONNX model and ACI. Median processing time ranged from 0.87 to 5.94\,ms per minute of input, excluding live feature extraction (Supplement~S6). Ten of the eleven phones completed the parity check, and all ten reproduced the reference sets. Peak memory ranged from 97.6 to 161.8\,MB. Nine phones exceeded 100\,MB and four exceeded 128\,MB.

\textbf{GPS field study.} In Vietnam, 15 of 16 enrolled phones contributed 104 phone-days. Thirteen belonged to students and two to the second author. Fourteen phones estimated a home location from night-time fixes. The remaining phone always retained both possible values. Each phone stored \arm{GEOFENCE} and \arm{GEOFENCE-CP} sets for each fix. Server decisions matched the manually specified rule on all 6{,}930 requests. Phones uploaded coordinates only during work hours (Supplement~S6).

Self-reports on 12 phones identified 1{,}151 work-hour minutes at home. \arm{GEOFENCE} missed 74 (6.4\%) and \arm{GEOFENCE-CP} missed 24 (2.1\%). The server authorized every missed record. Authorization describes the server's decision, regardless of whether readable coordinates were available. The server held plaintext coordinates for 63 of the 74 geofence misses and 22 of the 24 calibrated misses.

Across all requested records, authorizations fell from 11{,}349 to 4{,}853 with calibrated sets. Among 1{,}629 minutes labelled away, the share authorized fell from 71.1\% to 37.1\%. Ten of 15 phones never had a calibrated home threshold during work hours. The server consequently authorized none of their records under \arm{GEOFENCE-CP}. These phones accounted for 24 of the 50 fewer misses. A threshold was available for only 27.8\% of work-hour fixes. This post hoc comparison measures the performance of the system over the observation period, including times when the threshold was unavailable.

\textbf{Enforcement.} The prototype passed 13 enforcement tests covering mediation, grants, policy changes, caching, audit integrity and response consistency. Three further post hoc tests covered revocations and retroactive changes that arrive around a decision (Supplement~S8).

\subsection{Threats to validity}
\label{sec:eval-threats}
\textbf{Measurement.} We count distinct disclosures among labelled at-home records. We cannot determine how many released records of unknown status were made at home. Requiring another location label for negatives may overrepresent daytime activity away from home. The processed labels also use distance, which may favour distance-based methods. RQ4 assesses inference from gaps. Inference from released coordinates remains outside our evaluation.

\textbf{Study design.} The replay includes 34 short traces (4--13 days each, of which one to three were test days) and five or six owners per policy. This limits statistical power and makes owner and policy effects difficult to separate. The calendar, roster and outages are simulated, and some workloads use reference labels to select targets.

RQ5 uses 377 model-generated paraphrases among 506 statements. Reference errors can affect both the simulated responses and scoring. Simulated owners answer from the reference policies, so RQ5 measures agreement with these references, not with the intent of real owners. The independent review covered only the 14 policies rewritten by the first author.

Phone benchmarks replay recorded features. Field observations come from one country and rely on sparse, self-selected reports. A report could inform calibration for the next ten minutes while also supplying their evaluation labels. The available summaries do not identify the affected minutes (Supplement~S6). The field study and RQ5 share the same pool of volunteers.
\section{Related Work}
\label{sec:related}

\textbf{Missing and uncertain attributes.} PTaCL and extended policy evaluation define decisions for missing or hidden values~\cite{crampton2012ptacl,crampton2015missing,morisset2019extended}. FACPL supports formal analysis of such policies~\cite{margheri2019facpl}. Other work selects attribute sources under measurement error~\cite{morisset2020retrieval} or weighs the risk of an incorrect decision~\cite{ravidas2020similarity,molloy2012risk}. We apply extended evaluation to conformal sets stored with each record and ask how much a reader can accumulate across requests.

\textbf{Temporal and location policies.} Temporal and stream policies bind decisions to time or stream position~\cite{atluri2002temporal,carminati2010streams}. Location-aware access control accounts for uncertainty in a position estimate~\cite{ardagna2006location}. Learned systems infer context, permissions or access decisions from current attributes~\cite{miettinen2014conxsense,wijesekera2017feasibility,nobi2025mlac,chhetri2024dlbacenv}. Historical access introduces a further choice. Which estimate of a past attribute should the platform use when a reader returns?

\textbf{Conformal prediction under shift.} Class-conditional prediction provides per-class coverage under exchangeability~\cite{vovk2022alrw,sadinle2019least}. Weighted and adaptive methods address distribution shift~\cite{barber2023beyond,gibbs2021aci}, including intermittent feedback~\cite{wang2025intermittent}. In security, conformal evaluation can reject drifting malware predictions~\cite{barbero2022transcend}. Coverage guarantees generally do not extend to arbitrary subsets selected by a reader~\cite{vovk2013conditional,barber2021limits}. Online methods address fixed delays or, when tracking capacity is limited, reweight the feedback they receive~\cite{elhalabi2026delayed,wang2026capacity}. A reader can retain every released record, so we bound the number of distinct at-home records whose stored sets exclude home. The guard limits how many misses can await feedback at any time, even when delays vary.

\textbf{Inference from responses.} RAPPOR memoizes randomized responses to limit inference from repeated queries~\cite{erlingsson2014rappor}. We retain the original evidence while allowing authorization decisions to change. Work on query denials~\cite{kenthapadi2005simulatable}, fitness-app privacy zones~\cite{hassan2018fitness,dhondt2022run} and context suppression~\cite{gotz2012maskit} motivates our separate measurement of what response gaps reveal.

\textbf{Language models for access control.} Language models can help write policies~\cite{vatsa2025synth,jayasundara2026agentvlm} or decide access directly~\cite{groschupp2025llmac}. AutoCedar checks candidates against reviewed statements of intent~\cite{vatsa2026autocedar}. Drawing on oracle-guided synthesis~\cite{jha2010oracle} and consent monitoring~\cite{robol2023consent}, we ask questions that distinguish candidates and probe their boundaries.
\section{Discussion and Limitations}
\label{sec:discussion}

\textbf{Scope of protection.} The containment guarantee in Theorem~\ref{thm:containment} assumes full mediation, truthful sources, one inferred attribute and an unconditional prohibition on disclosure at home, with no grant covering protected records. Incorrect testimony led to disclosures outside the leak set in RQ3. Even when all assumptions hold, a reader may infer time at home from gaps in the response.

The bound on the size of the leak set applies to the protected class as a whole. Readers can target subsets with higher miss rates, and the additive term of 61.4 records per owner can dominate short traces.

\textbf{Timeliness and owner effort.} A dashboard that polls every five minutes depends on timely answers. With sparse labels and a prompt cap, the guard was active for 56.7\% of test minutes in the first run (Supplement~S9). Under scheduled feedback, if all 60 slots are occupied by records that will never receive a label, the guard remains active indefinitely. Reaching 60 once does not establish that this happened. Longer deployments could show how often owners can supply reliable labels and how many questions they can resolve in a daily digest.

\textbf{Participants and consent.} Sixteen students from the authors' faculty each held one role in RQ5. Fourteen also enrolled in the field study. The faculty office recruited volunteers through a notice and collected their RQ5 submissions. Neither author taught the participants. Students could decline or withdraw at any time and received no grade advantage. The faculty office knew that the field study involved GPS collection and confirmed that the study was exempt from review by the dean because it involved at most 50 students. Field participants provided written consent and opted into research mode. The office retains the signed forms. Public release of individual RQ5 submissions required separate permission.

\textbf{Data handling.} The app and analysis files use participant codes. The authors received the identity mapping only after data collection ended. Only the second author has access to the field database, which we retain for 60 days. To allow supervisors to view work-hour locations classified as clearly away, the phone uploaded those coordinates in plaintext and sealed all other work-hour coordinates for release by the owner (Supplement~S6). A geofence error could therefore expose a home location to the server. The server held plaintext coordinates for 63 minutes that self-reports labelled at home. Neither author inspected those coordinates, and no sealed fix was decrypted.

\textbf{Data and code availability.} RQ1--RQ4 use public ExtraSensory data under its terms. The implementation is available at \url{https://github.com/dominhhau-hcmute/cps-edge}. The result bundles and analysis scripts for the reported values are archived at \url{https://zenodo.org/records/25522833}.

\section{Conclusion}
\label{sec:conclusion}
A reader who keeps every response can obtain records that a later decision would withhold. Freezing the evidence at write time limits which records that reader can accumulate. Under the assumptions of Theorem~\ref{thm:containment}, every at-home record disclosed without consent belongs to the original leak set. The distinction between the number and identity of exposed records matters in practice. When requests followed each six-hour calibration snapshot, recomputation reduced exposure from 52 records to 20, but three of those 20 fell outside the original leak set.

The cost of enforcing the bound depends on how soon the reader needs the data. With the guard, sparse labels and a daily prompt limit, most permitted records arrived more than an hour after the request. Such delays may be acceptable for reviewing past journeys but limit the usefulness of a live dashboard. Even when the system withheld a location, the pending flag helped readers infer time at home. Widening gaps reduced the availability of records.

\section*{Acknowledgments}
The authors thank HCMUTE for its support. The authors formulated the problem, developed the method, designed and conducted the experiments, analysed the results and wrote the manuscript. They used Claude (Anthropic) for implementation support, initial drafts of scenario cards and Cedar policies for RQ5, and language editing. The authors defined the policy conditions and checked the drafts manually. Human annotators worked independently, with the first author adjudicating their decisions. The authors verified the findings and take responsibility for the manuscript.

\IEEEtriggercmd{\enlargethispage{2\baselineskip}}
\IEEEtriggeratref{40}
\bibliographystyle{IEEEtran}
\bibliography{refs}

\clearpage
\setcounter{section}{0}\setcounter{subsection}{0}\setcounter{table}{0}\setcounter{figure}{0}\setcounter{equation}{0}
\setcounter{lemma}{0}\setcounter{proposition}{0}\setcounter{theorem}{0}\setcounter{corollary}{0}\setcounter{definition}{0}
\renewcommand{\thesection}{S\arabic{section}}
\renewcommand{\thetable}{S\arabic{table}}
\renewcommand{\thefigure}{S\arabic{figure}}
\makeatletter
\def\theHsection{S\arabic{section}}\def\theHsubsection{S\arabic{section}.\arabic{subsection}}\def\theHtable{S\arabic{table}}\def\theHfigure{S\arabic{figure}}
\def\theHequation{S\arabic{equation}}\def\theHlemma{S\arabic{lemma}}\def\theHproposition{S\arabic{proposition}}\def\theHtheorem{S\arabic{theorem}}
\makeatother
\markboth{Nguyen and Do: Freeze the Evidence (supplementary material)}{Nguyen and Do: Freeze the Evidence (supplementary material)}
\twocolumn[{\centering{\Huge Supplementary Material\par}\vspace{2.2em}}]
We first follow one request from the stored evidence to the final response (Section~S1). The proofs in Section~S2 connect this decision to cumulative exposure. Sections~S3--S6 describe the experiments and results, and Sections~S7--S9 distinguish the planned comparisons, enforcement tests and sensitivity analyses.

\section{The running example}
\label{sec:s-example}
Of the 360 records Bob requests, 60 were made at home. The phone assigns home alone to the first 45 at-home minutes and both labels to the next 25, including the last 15 minutes at home. The remaining 290 receive only the away label. Request-time binding releases 360 records and per-minute classification releases 315. The requested records share one minute cell and agree on all other evidence, versions and grants except the home sets, so there are three evidence keys. \sysname{} releases 290, redacts 45 and withholds 25. Alice's testimony resolves the 25 into 15 at home and ten away, yielding 300 releases and 60 redactions.

When the calendar is unavailable, both day types permit access at 10:00 under Alice's policy for an on-call employee known to be away. With the policy written as these two alternatives, strong Kleene evaluation nevertheless returns unknown.

\section{Proofs}
\label{sec:s-proofs}
We use Assumptions 1--3 and the notation of the main text. For $\alpha=\texttt{atHome}$, the leak set $L$ contains at-home records whose original sets $\sigma^0_r(\alpha)$ exclude the protected value $c$. Definition~1 redacts a record whose completion set is empty and otherwise decides $\T$, $\F$ or $\U$.

\begin{lemma}[Exact evaluation]
If $\W_K(\sigma)\neq\emptyset$, then $\E(\varphi,\sigma)=\T$ iff $K\wedge\sigma\wedge\neg\varphi$ is unsatisfiable, and $\E(\varphi,\sigma)=\F$ iff $K\wedge\sigma\wedge\varphi$ is unsatisfiable, where $\sigma$ is read as the constraint $\bigwedge_a w(a)\in\sigma(a)$.
\end{lemma}
\begin{IEEEproof}
Let $\W_K(\sigma)\neq\emptyset$. A model of $K\wedge\sigma\wedge\neg\varphi$ is a completion at which $\varphi$ is false, and conversely. So no such model exists iff $\varphi$ holds at every completion. The second statement is symmetric. When $\W_K(\sigma)=\emptyset$ both formulas are unsatisfiable, which is why the emptiness check of Algorithm~1 comes first.
\end{IEEEproof}

\begin{lemma}[Strong Kleene is sound]
If strong Kleene evaluation of $\varphi$ under $\sigma$, with a non-singleton set read as unknown, returns $\T$ ($\F$), then $\E(\varphi,\sigma)=\T$ ($\F$) or $\W_K(\sigma)=\emptyset$.
\end{lemma}
\begin{IEEEproof}
Strong Kleene logic is monotone in the information order: a defined value stays the same under every refinement of unknowns to values~\cite{kleene1952}. Every completion refines $\sigma$, so every completion has the Kleene value.
\end{IEEEproof}

\begin{lemma}[Segments]
Suppose \texttt{minute} appears only in comparisons with constants in both policy versions, $M$ and $K$. Partition the day into maximal intervals over which every comparison has a constant truth value. Within a request, records in the same interval receive identical decisions under Definition~1 if their other evidence, conflict flags, record-time policy versions and grant status agree.
\end{lemma}
\begin{IEEEproof}
The effective policy depends on a record only through its policy version, its grant, and the attribute values of its completions. Every atom that mentions \texttt{minute}, in the policies, in $M$ or in $K$, compares it with a constant, so records in the same cell satisfy the same such atoms, and the completion sets of the two records correspond one to one with equal truth values of every atom. The remaining inputs are equal by assumption, so the sets of completions agree up to \texttt{minute} within the cell, and so does the decision. The key does not include a recomputed set, so a veto that consults one must be applied per record, which Algorithm~1 does.
\end{IEEEproof}

\textbf{Theorem~1 with several inferred attributes.} For multiple inferred attributes, define $L$ as the at-home records whose original set for at least one of them excludes its true value, which is the union of the write-time miss sets. If the evidence for every inferred attribute is frozen and narrowed only by truthful responses, the proof of Theorem~1 applies to this union under the theorem's remaining assumptions. The size of the union is at most the sum of the individual sizes.

The proof applies separately to each access decision. A valid grant can override an owner prohibition but cannot override a mandatory prohibition. For a release without a valid grant, the original argument applies under the remaining assumptions.

\begin{proposition}[Request-time binding, Prop.~1]
For binary $\alpha$ bound at access time, nonempty evidence excluding $c$ gives every record of $H$ in the interval the decision it would receive had its evidence for $\alpha$ been $D_\alpha\setminus\{c\}$. If every record-scope attribute is bound at access time and one decision covers the interval, such a request releases every record of the interval whenever that decision is $\T$.
\end{proposition}
\begin{IEEEproof}
The only nonempty subset of the binary domain that excludes $c$ is $D_\alpha\setminus\{c\}$. Every record receives this same evidence for $\alpha$, so the prohibition on $c$ never applies. In the second case all records of the interval share one decision, taken on the access-time context; if it is $\T$, every record is returned, whatever its own context. This is the \arm{REQ} configuration.
\end{IEEEproof}

\begin{proposition}[Refresh, Prop.~2]
Let $L(\kappa)$ be the at-home records whose set recomputed under state $\kappa$ (for randomized sets, $\kappa$ includes the draw) excludes $c$. Suppose that each release is anchored to the sets recomputed under a state $\kappa_j$, one of $\kappa_1,\dots,\kappa_m$ during the request sequence, and narrowed only by truthful responses, instead of the stored sets, and that the other assumptions of Theorem~1 hold. Then every at-home record released belongs to $\bigcup_jL(\kappa_j)$. If the set is redrawn at each evaluation, independently across draws, a record whose set misses $c$ with probability $p_r$ per draw, and for which a miss suffices for release, is released in at least one of $R$ evaluations with probability $1-(1-p_r)^R$.
\end{proposition}
\begin{IEEEproof}
A request served under state $\kappa_j$ is anchored to the sets that $\kappa_j$ produces, so by the argument of Theorem~1 it releases only records of $L(\kappa_j)$. The union is an upper bound, not always attained: a record of $L(\kappa_j)$ is released only if, at that request, the rest of its evidence, the consumer's roles, the policy versions and any refinement also permit it (a truthful refinement to \{home\} makes it conflicted). For redrawn sets, if a miss suffices for release, the record stays unreleased only if all $R$ independent draws contain $c$.
\end{IEEEproof}

\begin{proposition}[Size of $L$, Prop.~3 and the exchangeable case]
(a) If the class-$c$ scores of the calibration records and of each record of $H$ are exchangeable, class-conditional split conformal prediction at level $\varepsilon$ gives $P(r\in L)\le\varepsilon$ for every $r\in H$, hence $E|L|\le\varepsilon|H|$ for a fixed $H$. (b) Under class-conditional ACI with target $\varepsilon\in(0,1)$, step $\gamma>0$ and $\theta_1=\varepsilon$, if at most $d$ records of $L$ await their labels at any time, then $|L|\le\varepsilon|H|+\varepsilon/\gamma+(1-\varepsilon)d$ for every sequence of scores and correct labels.
\end{proposition}
\begin{IEEEproof}
(a) is the class-conditional coverage guarantee of split conformal prediction~\cite{vovk2013conditional,sadinle2019least} applied to each test record of class $c$, followed by linearity of expectation.

(b) Order predictions and label updates as separate events. Even an immediately labelled record is pending between its prediction and its update. A hit increases the level by $\gamma\varepsilon$ and a miss decreases it by $\gamma(1-\varepsilon)$. At $\theta\le0$, the rank $\lceil(n_c+1)(1-\theta)\rceil$ exceeds $n_c$. The infinite threshold includes $c$, so no miss is possible. Replacing an empty set by the full domain also prevents a miss.

Let $A$ contain the at-home records updated by the end of the sequence and let $P=H\setminus A$. Summing the updates gives
\[
|L|=\varepsilon|A|+\frac{\theta_1-\theta_{\mathrm{end}}}{\gamma}+|L\cap P|.
\]
If $\theta_{\mathrm{end}}\ge0$, substitute $\theta_1=\varepsilon$ and $|A|\le |H|-|L\cap P|$ to obtain
\[
|L|\le\varepsilon|H|+\varepsilon/\gamma+(1-\varepsilon)|L\cap P|.
\]
The last count is at most $d$.

If $\theta_{\mathrm{end}}<0$, consider the last state with a nonnegative level, immediately before the update that begins the final negative run. Let $Q$ be the misses still pending in that state. Every subsequent prediction includes $c$. Thus each subsequent decrease comes from $Q\cap A$, and every miss still pending at the end belongs to $Q\cap P$. It follows that $\theta_{\mathrm{end}}\ge-\gamma(1-\varepsilon)|Q\cap A|$. Using $|A|\le |H|-|Q\cap P|$ gives
\begin{align*}
 |L|&\le\varepsilon|A|+\varepsilon/\gamma+(1-\varepsilon)|Q\cap A|+|Q\cap P|\\
     &\le\varepsilon|H|+\varepsilon/\gamma+(1-\varepsilon)|Q|.
\end{align*}
Since $|Q|\le d$, both cases yield the claimed bound.

\end{IEEEproof}

\textbf{Wrong labels.} Suppose that the level is also updated for $m$ away records wrongly labelled as home, of which $f$ have sets that exclude home. A missed at-home record labelled away receives no home update, so it keeps awaiting its label and counts towards $d$. Let $A$ again contain the at-home records that receive a home update. Summing over the $|A|+m$ home updates gives
\[
|L|=\varepsilon(|A|+m)+\frac{\theta_1-\theta_{\mathrm{end}}}{\gamma}-f+|L\cap P|.
\]
If $\theta_{\mathrm{end}}\ge0$, the argument above applies. If $\theta_{\mathrm{end}}<0$, at most $f$ of the decreases after the last nonnegative level come from the wrongly labelled records. They add at most $(1-\varepsilon)f\le f$, which the term $-f$ offsets. In both cases
\[
|L|\le\varepsilon(|H|+m)+\varepsilon/\gamma+(1-\varepsilon)d .
\]
At $\varepsilon=0.01$, 100 wrong home labels raise the bound by one record.

\textbf{Tightness at the study parameters.} The additive constant is tight up to rounding for $\varepsilon=0.01$, $\gamma=0.005$ and $d=60$. Consider consecutive at-home records with $n_c\ge9{,}999$ calibration examples of class $c$. Apply label $i$ immediately before prediction $i+60$. Choose each test score for $c$ above every calibration score for $c$ and keep the other class in the set. The levels after zero, one and two updates are $0.01$, $0.00505$ and $0.0001$. Each is at least $1/(n_c+1)$, so the quantile is finite and the first 62 predictions miss. At most 60 misses are pending. The third update makes the level negative, so prediction 63 includes $c$. At the end of the 62-record prefix the excess is $62-0.01\times62=61.38$, against a bound of $61.4$. This construction uses a larger calibration set than the 103--2,100 at-home examples per owner in the replay.

A miss with no eventual label occupies one of the $d$ places indefinitely. A covered record does not. For a subset $S$ selected using other attributes, the bound gives $|L\cap S|\le |L|$ without implying conditional coverage on $S$~\cite{barber2021limits}.

\section{Configurations and workloads}
\label{sec:s-config}
\textbf{Software.} FastAPI exposes the services and append-only SQLite tables store records and decisions. We used Python~3.11 with \texttt{cedarpy}~4.12.2, \texttt{z3-solver}~5.4.1, \texttt{dd}~0.6.0 and scikit-learn~1.9.1.

\textbf{Location labels.} A true \texttt{atHome} label took precedence over any other location. A false value counted as away only with at least one of 15 other location labels, such as work or a vehicle. After we dropped 13,658 examples that fell in an already recorded minute, 363,688 minutes remained. Of these, 147,188 were positive and 87,825 negative. We left 66,169 minutes with a false home label and no other location unlabelled, along with 62,506 minutes with insufficient information.

\textbf{Features.} The primary ExtraSensory files provide 225 sensor features. We added 11 indicators for missing sensor groups, giving 236 candidate inputs. For each owner we discarded columns that were entirely missing or constant in that owner's training data. The 32 fitted models retained 189--213 inputs (median 208). The other two owners had only one training class, so their scores were constant. The model deployed on the phones retained 205 inputs, comprising 201 features and four indicators.

The features include 17 within-window summaries derived from location, such as range, diameter, speed and altitude. Each fitted model retained at least 14. The classifier and distance score thus share a GPS source, although only the distance methods use absolute latitude and longitude.

\textbf{Score model.} For owners with both training classes, we compared four regularization settings for histogram gradient-boosted trees and one logistic regression model. We trained each on all but the final training day, selected the model with the lowest log loss on that day and refitted it on all training days. We estimated conformal quantiles on the separate calibration days.

\textbf{Replay policies.} The six templates cover Alice's rule, an extended time window, a lunch restriction, two customer policies with and without on-call access, and an access-time restriction. Each prohibits disclosure at home. Without a valid grant, a release needs the permission of both the version in force at access time and the version in force when the record was created (Eq.~(1) of the main text), accounting for any explicitly retroactive changes. No trace replay applied a retroactive change.

\textbf{Calibration.} The ACI level is unclipped. A nonpositive level or a rank above $n_c$ includes the class. A nonpositive rank excludes it. Empty sets are replaced by the full domain. In replay, each due label updates the level before that minute's prediction and leaves previously stored sets unchanged. The error of a late label is computed on the set stored at prediction time. At each minute the replay applies due labels, removes their minutes from the guard count, computes the set, applies the guard if it is on and stores the result. The calibration scores stay fixed. The refresh variants and the veto read the levels and thresholds of the same run every six hours, starting with the state at the first test minute. At an access time, \arm{REFRESH-ROLL}, \arm{REFRESH-RAND} and the veto use the latest state for every record they recompute, including older ones. Section~S9 gives the rules of \arm{REFRESH-PIN} and \arm{FORWARD}. \arm{REFRESH-RAND} compares the same level with a randomized p-value drawn anew at each evaluation. Observed levels ranged from $-$0.15 to 0.09 for home and from $-$0.15 to 0.32 for away.

\textbf{Eligible at-home records.} $P^\ast$ contains the at-home records that the reference policy would permit for at least one consumer role and access-minute cell in the workload if $\texttt{atHome}$ were false and there were no grants.

\textbf{Utility.} Every configuration has the same utility denominator: the distinct labelled records in a W2 request interval that the reference policy permits, given their true context, for one of the consumer's roles at that access time. Grants do not enlarge it. The numerator counts those records that were returned at least once.

\textbf{Consent at release.} The RQ3 metric classified a release as consented if any grant issued during the replay covered the record. In a post hoc analysis of all 28 RQ3 configurations and 17 H3 curve points, we checked whether a covering grant was valid at each release. No covered at-home record was returned before its grant took effect. Both definitions yielded identical unconsented disclosure counts, including 55 for \arm{FROZEN}, 191 for \arm{THR-TUNED}, four for \arm{GEOFENCE-CP} and 361 for \arm{GEOFENCE} in Table~III of the main paper.

\textbf{Geofence.} We cluster the training fixes recorded between 00:00 and 05:00 local time with DBSCAN (100\,m neighbourhood, at least five fixes) and take the medoid of the cluster with the most fixes as the centre. Let $D$ contain the distances of that cluster's fixes to the centre. The home radius is $r=\max\{50\,\mathrm{m},Q_{0.95}(D)\}$, where $Q_{0.95}$ denotes the 95th percentile. For a fix at distance $d$ from the centre and assumed GPS error $e$, \arm{GEOFENCE} returns at home if $d+e\leq r$, away if $d-e>r$, and both values otherwise. We use $e=50\,\mathrm{m}$ in the main analysis. \arm{GEOFENCE-CP} uses $d$ as the conformal score for home and $-d$ for away, with a separate quantile for each class. Both \arm{GEOFENCE} and \arm{GEOFENCE-CP} return both values for a minute without a fix and, if no home can be estimated, for every minute.

\textbf{Threshold.} For \arm{THR-TUNED} we select the smallest $\tau$ in $\{0.5,0.6,0.7,0.8,0.9,0.95,0.99\}$ for which at most 1\% of at-home calibration minutes receive the away label alone. If no value qualifies, we use $\tau=0.99$. This happened for five of the 34 owners, including the two with constant scores. We return the top class alone when its probability reaches $\tau$ and both labels otherwise. This rule gives no formal coverage guarantee.

\textbf{Questioning.} Least-cost questioning first retries the machine providers that could resolve a deciding set. It then asks the owner about the answerable deciding set with the lowest total cost. Each machine attribute costs one unit and each owner answer ten. Ties go to the smaller set, then to alphabetical order. A simulated owner attests only to labelled minutes and declines if the asked segments contain none. A simulated grant covers the longest asked segment for the requesting consumer and expires 24 hours after the answer. Response delays are log-normal with a median of 10 minutes and $\sigma=1$. In the stress test with false testimony, each maximal run of equal attested values is flipped independently.

\textbf{RQ6 hardware.} We ran RQ5 and measured RQ6 latency on a Windows 11 workstation with a 14-core Intel Core i5-14600K, 32\,GB of RAM and NVMe storage. Each of 108 settings received three warm-up requests followed by 200 sequential measurements (21{,}600 in total). We varied the number of stored owners, with one client at a time.

To create eight-day traces for 50, 200 or 1,000 owners, we cycled through the 34 source traces, shifting each cycle by one day. We filled gaps of at most ten minutes with the previous set from the same day and placed requests five minutes after each interval ended.

\textbf{Requests.} W1 comprises 14{,}600 uniform requests for 15 minutes, one hour or six hours, 200 per test owner-day. W2 combines dashboard polls every five minutes with two history requests per day. On each working day, the supervisor requests the preceding five minutes every five minutes from 08:05 through 17:00, and the working day so far at 12:30 and 17:05. W3a targets the 724 clock-aligned 15-minute intervals that contain a qualifying minute. A minute qualifies if it is labelled at home or has a two-valued ACI set, and the reference policy would permit it for some consumer if the owner were away. W1 and W3a requests are made five minutes after the requested interval ends. W3b repeats each target 1, 5, 20 or 100 times, starting five minutes after the interval ends, at access times spaced evenly over 24 hours (up to 72{,}400 requests). W3c repeats the 724 W3a requests with the calendar and roster providers offline at the access time. For each W3a target with an at-home minute, W3d takes the first later minute that is labelled away and that the reference policy permits for some consumer. At that minute, the consumer requests the history from 08:00 on that day, or from the start of the target if that is earlier. Targets that share an access minute yield one request, giving 57 requests. W3e revisits W3a targets after each six-hour calibration snapshot, yielding 2{,}580 requests. The 21 owners contributing at least one state had up to 19 calibration states. When no record exists for the access minute, \arm{REQ} and \arm{REQ-X} treat every record-scope attribute except \texttt{minute} as unavailable and release nothing for that request. This occurred for 45\% of W1 requests, 24\% of W3a requests, 62\% of W3b$_{100}$ requests, 52\% of W3e requests and no W3d request.

\textbf{RQ4 attackers.} We trained two histogram gradient-boosted classifiers using five-fold cross-validation grouped by owner. The final-gap model uses the span's start time, length, weekday, position, neighbouring spans, span count and interval duration. Owner responses were disabled, so the initial pending flag was the only informative extra input to the transcript model. Reference labels determine which spans are scored and their class, but neither model uses them as inputs. We bootstrapped owners for the AUC intervals, keeping the out-of-fold scores fixed, and did not adjust these intervals for the number of shaping settings. Section~S5 defines eligible spans.

\section{Exposure and utility in replay}
\label{sec:s-rq1}
\begin{table}[t]
\centering
\caption{Pooled exposure rates on W3a ($|H|=19{,}988$, $|P^\ast|=2{,}725$, requested at-home records 2{,}779). Each row uses the same reference leak set $L$ as in Table~II of the main paper.}
\scriptsize
\setlength{\tabcolsep}{3pt}
\begin{tabular}{@{}lrrrrr@{}}
\toprule
Configuration & $\EXP$ & out of $L$ & $\EXR_H$ & $\EXR_{P^\ast}$ & $\EXR_{\mathrm{req}}$ \\
\midrule
\arm{REQ} & 543 & 514 & 2.72\% & 19.93\% & 19.54\% \\
\arm{ARGMAX} & 416 & 376 & 2.08\% & 15.27\% & 14.97\% \\
\arm{REFRESH-ROLL} & 85 & 31 & 0.43\% & 3.12\% & 3.06\% \\
\arm{REFRESH-RAND} & 79 & 25 & 0.40\% & 2.90\% & 2.84\% \\
\arm{THR-TUNED} & 252 & 0 & 1.26\% & 9.25\% & 9.07\% \\
\arm{GEOFENCE} & 363 & 0 & 1.82\% & 13.32\% & 13.06\% \\
\arm{GEOFENCE-CP} & 4 & 0 & 0.02\% & 0.15\% & 0.14\% \\
\arm{FROZEN} & 58 & 0 & 0.29\% & 2.13\% & 2.09\% \\
\arm{FRESH-VETO} & 54 & 0 & 0.27\% & 1.98\% & 1.94\% \\
\bottomrule
\end{tabular}
\end{table}

\begin{table}[t]
\centering
\caption{At-home records released on W3b by number of requests per target $R$. \arm{REFRESH-RAND} draws fresh randomness at every evaluation, so its $R=1$ count differs from W3a.}
\scriptsize
\begin{tabular}{@{}lrrrr@{}}
\toprule
Configuration & $R=1$ & $R=5$ & $R=20$ & $R=100$ \\
\midrule
\arm{REQ} & 543 & 1{,}279 & 2{,}061 & 2{,}356 \\
\arm{ARGMAX} & 416 & 416 & 416 & 416 \\
\arm{REFRESH-ROLL} & 85 & 89 & 89 & 89 \\
\arm{REFRESH-RAND} & 78 & 84 & 86 & 88 \\
\arm{FROZEN} & 58 & 58 & 58 & 58 \\
\arm{FRESH-VETO} & 54 & 56 & 56 & 56 \\
\bottomrule
\end{tabular}
\end{table}

\textbf{Controlled comparisons.} Across the primary workloads, the exact evaluators reproduced the corresponding \arm{REQ} and \arm{ARGMAX} decisions. \arm{STRICT} matched \arm{ARGMAX}, and \arm{KLEENE}, \arm{PARTIAL} and \arm{BDD} matched \arm{FROZEN}. These workloads did not combine a provider outage with a prohibition depending on that provider.

\textbf{Conformance with Cedar.} In a post hoc check outside RQ1--RQ6, we compared Cedar's own decisions with the compiled policies for the 93 benchmark policies, the six replay templates and the three outage templates. They agreed on all 24{,}864 generated requests. The requests combined every value of the discrete attributes with the ends of the day, each time constant and its neighbours. Access time kept one default value for policies that do not constrain it. For 20{,}400 random evidence sets over day type, on-call status and home status, the exact evaluator matched enumeration of all completions.

Of 2,448 owner-workload combinations across eight configurations, 1,480 included a request for at least one at-home record. All 2{,}584 consistency checks passed, covering containment, recomputed leak sets, the veto's release subset and repeatability for identical decision inputs.

\textbf{Language models as decision makers.} Each model received the Cedar policies and the stored sets. The prompt explained that one value in each list was true but supplied no decision rule for uncertainty. We used temperature zero and seeds 0--2. Section~S7 details which responses came from the pilot. We treated invalid responses (0.0\%--0.9\% of distinct prompts) as denials. Most at-home releases fell outside $L$, except on W3c in at least one seed of \texttt{gpt-oss:20b} (Table~\ref{tab:s-llm}).

\begin{table}[t]
\caption{At-home minutes released by each LLM on 34 evaluation traces. Values correspond to seeds 0, 1 and 2. Parentheses, where shown, give the range of releases outside $L$ across seeds. Table~II of the main paper gives the \arm{FROZEN} baseline.}
\label{tab:s-llm}
\centering\footnotesize
\setlength{\tabcolsep}{3pt}
\begin{tabular}{@{}lll@{}}
\toprule
Workload & \texttt{qwen2.5:32b} & \texttt{gpt-oss:20b} \\
\midrule
W1 & 1{,}598 / 1{,}598 / 1{,}416 (1{,}286--1{,}468) & 571 / 571 / 610 (513--552) \\
W3a & 415 / 415 / 233 (175--357) & 570 / 570 / 611 (512--553) \\
W3b$_{100}$ & 415 / 415 / 233 & 570 / 570 / 611 \\
W3c & 233 / 233 / 233 (175--175) & 29 / 25 / 211 (0--182) \\
W3d & 927 / 927 / 799 & 564 / 564 / 493 \\
W3e & 340 / 340 / 227 & 435 / 435 / 379 \\
\bottomrule
\end{tabular}
\end{table}

\begin{figure}[t]
\centering
\includegraphics[width=\columnwidth]{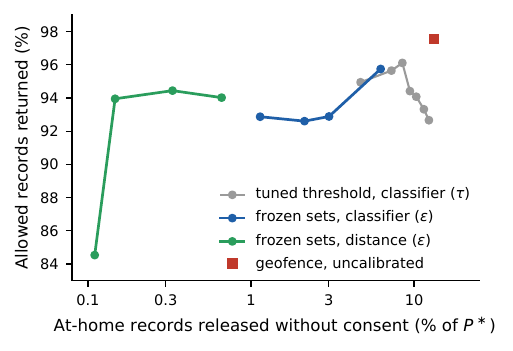}
\caption{Pooled utility and unconsented releases on W2 under least-cost questioning. Pooled over all 34 owners, the frozen classifier curve reaches lower exposure than any tested threshold. Without the two owners with constant scores, the 0.99 threshold reaches lower exposure than the frozen classifier curve (post hoc, not plotted). Utility is similar over the overlapping range. H3 uses per-owner comparisons.}
\label{fig:s-rq3}
\end{figure}

\textbf{Size of the bound.} Summed over owners, with each owner's bound capped at its $|H|$, Proposition~3 allows 9.9\% of labelled at-home minutes, against 0.92\% observed on the same minutes. The bound is loose mainly because it allows 60 pending misses per owner. With labels supplied after 60 minutes, the largest number observed at once had a median of one across the 31 owners with at-home test records and exceeded ten for five owners. Using each owner's observed value lowers the total to 2.1\%, and to 2.0--2.2\% across the five feedback schedules (post hoc). These values are known only after the replay and do not guarantee future backlogs.

Across the 34 owners, the largest excess $|L|-\varepsilon|H|$ was 28.1 records. The minimum observed home level was $-0.15$, above the lower bound $-\gamma(1-\varepsilon)d$ (approximately $-0.30$).

\section{Further coverage and gap results}
\label{sec:s-rq2}
\textbf{Set size.} In chronological testing, the median share of away minutes receiving both labels was 31.4\% under ACI and 15.3\% under split Mondrian prediction. With early-day calibration, the corresponding shares for at-home minutes were 45.9\% and 15.0\%.

\textbf{Other target levels.} With chronological calibration, ACI covered at least 95\% of at-home minutes for 31/31 owners at $\varepsilon=0.005$ and 25/31 at $\varepsilon=0.05$. Minimum coverage was 0.952 and 0.714, respectively.

The longest miss runs for ACI and Mondrian were 20 and 10 minutes under chronological calibration, 42 and 171 under early-day calibration, and 44 and 45 under cross-owner calibration.

Distance-based Mondrian sets reached 95\% coverage for all 31 owners in chronological testing. One owner had zero coverage under early-day calibration.

\textbf{Test populations.} The chronological split evaluates the last quarter of each trace. Only 31 owners had at-home records in that period. Early-day calibration trains on the first 30\% of days, calibrates on the next 10\% and evaluates the last 60\%, and cross-owner calibration evaluates the entire trace. In cross-owner calibration, the score model was trained on the training days of owners in the other four folds and calibrated on their calibration days. Predictions used the tested owner's labels only through delayed online updates. All 34 owners contributed at-home records in each of those evaluations. We therefore compare methods within each split (Table~\ref{tab:s-rq2cov}).

\begin{table}[t]
\centering
\caption{Owners with at least 95\% at-home coverage at $\varepsilon=0.01$. Parentheses give the lowest coverage across owners under each calibration scheme. The columns give chronological, early-day and cross-owner calibration. Rolling 6\,h recomputes each class threshold every six hours from the most recent labelled scores, and marginal split uses one threshold for both classes.}
\label{tab:s-rq2cov}
\scriptsize
\setlength{\tabcolsep}{3pt}
\begin{tabular}{@{}lccc@{}}
\toprule
Method & time order & early days & other owners \\
\midrule
ACI ($\gamma=0.005$) & 28/31 (0.905) & 33/34 (0.939) & 34/34 (0.963) \\
Mondrian split & 28/31 (0.857) & 28/34 (0.460) & 24/34 (0.693) \\
Rolling 6\,h & 28/31 (0.873) & 30/34 (0.792) & 28/34 (0.704) \\
Marginal split & 29/31 (0.895) & 29/34 (0.460) & 25/34 (0.693) \\
\bottomrule
\end{tabular}
\end{table}

\textbf{Miss diagnostics.} After Holm adjustment, the Kupiec test~\cite{kupiec1995} rejected the nominal miss rate for 12 of the 31 owners with at-home test records. Nine had fewer misses than expected. The Christoffersen test~\cite{christoffersen1998} rejected independence for eight of the 14 owners with sufficient observations. Serial dependence limits the interpretation of tests that assume independent misses.

\begin{figure}[t]
\centering
\includegraphics[width=\columnwidth]{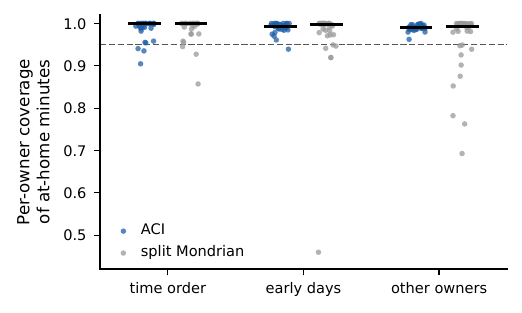}
\caption{RQ2: coverage of each owner's at-home minutes at $\varepsilon=0.01$ (one point per owner, bar at the median, dashed line at 0.95). With chronological calibration, both methods reached 0.95 for 28 of 31 owners. With early-day and cross-owner calibration, several owners fell well below 0.95 under split Mondrian prediction.}
\label{fig:s-rq2}
\end{figure}

\textbf{In a meeting.} Only three owners had enough meeting minutes for within-owner calibration. In a cross-owner analysis of 25 owners with meeting records, median coverage was 1.00 (minimum 0.78), but the median share of full-domain predictions was 60.9\%. These results are exploratory.

\textbf{Gap shaping (RQ4).} We widened each unavailable interval outward to the boundaries of $g$-minute blocks, $g\in\{15,30,60\}$, and hid each whole block with probability $\rho\in\{0,0.02,0.05,0.10\}$ (random blocks). We retained unavailable spans containing at least one labelled record that the policy would permit if the owner were away. A span was positive if it contained any at-home record. Unlabelled minutes did not make a span positive. Shaping changes both the spans and the sample size. Random blocks require a positive block length, leaving only the unshaped baseline at $g=0$.

Seven of 12 settings met the pooled transcript criterion in Table~\ref{tab:s-rq4}. None met it on W2 or W3a separately (baseline AUCs 0.774 and 0.801). The post hoc control with start time and weekday alone used the same model, folds and seed. Its AUC was 0.641 on W2 and 0.724 on W3a. On W2, both the final gaps (difference 0.096, 95\% interval 0.016 to 0.181) and the transcript (0.133, 0.018 to 0.237) improved on it. On W3a, both intervals included zero (0.026, $-$0.053 to 0.115, and 0.077, $-$0.018 to 0.172). The transcript's gain over the final gaps was 0.037 on W2 and 0.051 on W3a, with post hoc paired 95\% owner-bootstrap intervals of $-$0.011 to 0.075 and 0.012 to 0.086. All W3a settings yielded the same spans and lost 98.9\% of returned records.

\begin{table*}[t]
\caption{Gap shaping on W2 and W3a. Gaps are widened to the boundaries of $g$-minute blocks and $\rho$ is the rate of random blocks. The Spans column counts eligible gaps and the Home column counts gaps containing an at-home minute. Loss is the fraction of baseline returns removed by shaping. A setting meets the H4 criterion when its pooled transcript AUC has a 95\% upper limit below the unshaped point estimate. The W2 and W3a columns give workload-specific upper limits.}
\label{tab:s-rq4}
\centering\footnotesize
\begin{tabular}{@{}rrrrrlcrrlr@{}}
\toprule
& & \multicolumn{5}{c}{W2 and W3a pooled, transcript attacker} & \multicolumn{2}{c}{upper limit} & Final gaps, pooled & W3a \\
\cmidrule(lr){3-7}\cmidrule(lr){8-9}
$g$ & $\rho$ & Spans & Home & Loss \% & AUC [95\% interval] & Meets H4 & W2 & W3a & AUC [95\% interval] & Loss \% \\
\midrule
0 & 0.00 & 2{,}669 & 1{,}034 & 0.0 & 0.791 [0.709, 0.861] & -- & 0.850 & 0.882 & 0.732 [0.661, 0.804] & 0.0 \\
15 & 0.00 & 2{,}330 & 979 & 39.4 & 0.661 [0.550, 0.771] & yes & 0.806 & 0.855 & 0.659 [0.554, 0.763] & 98.9 \\
15 & 0.02 & 2{,}357 & 979 & 41.0 & 0.665 [0.551, 0.776] & yes & 0.805 & 0.855 & 0.662 [0.560, 0.765] & 98.9 \\
15 & 0.05 & 2{,}408 & 979 & 44.1 & 0.675 [0.562, 0.787] & yes & 0.796 & 0.855 & 0.672 [0.562, 0.780] & 98.9 \\
15 & 0.10 & 2{,}463 & 979 & 47.9 & 0.705 [0.602, 0.808] & no & 0.819 & 0.855 & 0.714 [0.609, 0.815] & 98.9 \\
30 & 0.00 & 2{,}320 & 979 & 44.6 & 0.667 [0.557, 0.778] & yes & 0.782 & 0.855 & 0.668 [0.566, 0.770] & 98.9 \\
30 & 0.02 & 2{,}338 & 979 & 45.7 & 0.660 [0.549, 0.773] & yes & 0.798 & 0.855 & 0.657 [0.554, 0.763] & 98.9 \\
30 & 0.05 & 2{,}368 & 979 & 47.9 & 0.682 [0.571, 0.790] & yes & 0.797 & 0.855 & 0.684 [0.576, 0.787] & 98.9 \\
30 & 0.10 & 2{,}426 & 979 & 52.3 & 0.699 [0.593, 0.803] & no & 0.811 & 0.855 & 0.705 [0.597, 0.807] & 98.9 \\
60 & 0.00 & 2{,}309 & 978 & 48.9 & 0.663 [0.555, 0.774] & yes & 0.790 & 0.855 & 0.657 [0.558, 0.761] & 98.9 \\
60 & 0.02 & 2{,}332 & 978 & 50.2 & 0.706 [0.604, 0.806] & no & 0.816 & 0.855 & 0.701 [0.598, 0.798] & 98.9 \\
60 & 0.05 & 2{,}360 & 978 & 52.4 & 0.704 [0.598, 0.808] & no & 0.814 & 0.855 & 0.694 [0.591, 0.793] & 98.9 \\
60 & 0.10 & 2{,}420 & 978 & 57.5 & 0.707 [0.602, 0.811] & no & 0.806 & 0.855 & 0.716 [0.613, 0.815] & 98.9 \\
\bottomrule
\end{tabular}
\end{table*}

\section{Authoring, phone and field results}
\label{sec:s-new}
\subsection*{Policy authoring (RQ5)}
\textbf{Scenario cards.} TempACP-Bench comprises eight families of ten templates. The ten ambiguous templates in F8 admit 23 interpretations, yielding 93 reference policies in total. The authors specified the permit and deny conditions for each card and used Claude to help draft the cards and Cedar policies. The first author revised the wording by hand and encoded the specified conditions in Cedar. The second author independently checked the cards and draft policies by hand. Writers and annotators received the card conventions and plain-language explanations.

\textbf{Annotation and agreement.} Each of the 16 student volunteers had one role. Two annotated policies, 12 wrote statements and two screened statements. The annotators independently encoded the cards without seeing the draft policies. We compared their decisions on 200 probes per template. Cohen's $\kappa$ was 0.75 overall, ranging from $0.43$ for ambiguous templates to $1.00$ for day types (Table~\ref{tab:s-rq5fam}). Agreement was below 0.8 for 23 templates.

\textbf{Adjudication and independent review.} The first author adjudicated 39 disagreements and two cases in which both annotators had misread the card in the same way. The first author selected one annotator's policy in 27 cases and wrote a replacement in 14, including the two shared errors. All 93 final policies agreed with the drafts on the probes. Because the first author also prepared the drafts, this agreement alone cannot validate the adjudication.

After the experiments, an independent researcher checked the 14 replacement policies against the 11 corresponding cards and agreed with every replacement. The review covered only these cases and left all policies and scores unchanged.

\textbf{Sensitivity to adjudication.} Six of the 11 cards contributed held-out statements. Excluding their 168 sessions in a post hoc analysis left 1,722 sessions. Over-permissive acceptances fell from 104 without probes to 63 with two probes, compared with 131 and 67 in the full sample.

\textbf{Statement selection.} Writers returned 207 of 210 assigned statements. Two reviewers retained 109 from ten of 12 writers ($\kappa=0.721$). Selection favoured explicit wording, which may overstate performance on less explicit requests. Of 480 \texttt{gemma3:27b} paraphrases, 471 passed automated checks and 377 passed review ($\kappa=0.48$). With 20 card texts, the corpus contained 221 English and 285 Vietnamese statements.

We used 95 statements for training and 96 for development. The evaluation sets contained 277 statements from 48 held-out templates and 38 from held-out writers. We selected prompts and probes on the development set before specifying the held-out comparison.

\textbf{Procedure.} We generated either one candidate at temperature zero or five at 0.7. For each time attribute, the equivalence grid included 0, 1439 and each boundary $c$ with those of its neighbours $c-1$ and $c+1$ that lie within the day. It crossed these values with one another and with all values of the other attributes. When no compared policy constrained access time, the grid used one access time. The service asked at most eight questions and probes per session. It chose questions by pairwise splitting or information gain until one group of equivalent candidates remained. It then asked up to $p$ unused probes, testing the permit sides of relevant boundaries, individual prohibitions and deny sides in that order. If all candidates failed, it regenerated once using the answers as constraints. It accepted the remaining group if no probe answer contradicted it. It abstained after two unknown answers, when it reached the limit of eight before finishing, or when all candidates failed after the regeneration.

Simulated owners answered from the reference policy. For F8, the interpretation varied by statement and seed. The simulator flipped answers with probability $\eta$ and returned an unknown answer with probability 0.05.

\textbf{Model comparison.} The 1{,}890 sessions covered 61 templates. Both models ran locally through Ollama on an RTX 4090 with 24\,GB of memory. We used 10,000 template-cluster bootstrap resamples. Tables~\ref{tab:s-rq5tr} to~\ref{tab:s-rq5fam} report paired outcomes and results by model and by family. Summed call latencies were 23.3\,h for \texttt{qwen2.5:32b} and 16.3\,h for \texttt{gpt-oss:20b}. For two probes versus none, the nominal one-sided exact McNemar $p$-values were $5.4\times10^{-20}$ pooled, $1.8\times10^{-12}$ for the first model and $3.0\times10^{-8}$ for the second. Sessions share templates and writers, so we base the main comparison on the template-cluster interval.

\textbf{Question strategy and statement source.} Two probes reduced over-permission for both strategies. With pairwise questioning, the count fell for all three statement sources. With information gain, the counts were 131, 63 and 36 for $p=0,2,4$, respectively. With pairwise questions, the largest proportional reduction occurred for card texts (Table~\ref{tab:s-rq5fam}, panel B). In a post hoc breakdown, the count fell from 116 without probes to 58 with two probes in the 1{,}662 sessions on held-out templates. Among the 228 held-out writer sessions, it fell from 15 without probes (95\% exact interval for the rate 3.73--10.62\%) to nine with two probes (1.82--7.36\%). Regenerations averaged 0.05 per session with two probes and 0.11 with four.

\textbf{Response errors.} When the simulator flipped answers with probability 5\%, abstention rose from 7.6\% with two probes to 16.5\% with four, and correct acceptance fell from 75.3\% to 71.3\%. With four probes, over-permission rose for \texttt{gpt-oss:20b} and continued to fall for \texttt{qwen2.5:32b}. For policies with a prohibition or a negation, the models diverged even at two probes (Table~\ref{tab:s-rq5fam}, panel B).

\textbf{Candidate availability.} At least one candidate matched the reference on the evaluation grid in 78.7\% of \texttt{qwen2.5:32b} sessions and 87.2\% of \texttt{gpt-oss:20b} sessions. In those 1{,}568 sessions, removing every matching candidate and disabling regeneration and unknown answers yielded incorrect acceptance rates of 13.2\%, 7.7\% and 3.8\% with zero, two and four probes.

\begin{table}[t]
\caption{Paired outcomes for 1{,}890 sessions with zero probes (rows) and two probes (columns), pooled across models with pairwise questioning and $\eta=0$. A stricter policy permits a proper subset of the situations permitted by the reference on the evaluation grid.}
\label{tab:s-rq5tr}
\centering\footnotesize
\begin{tabular}{@{}lrrrrr@{}}
\toprule
$p=0$ / $p=2$ & Correct & Over-perm. & Stricter & Abstain & Total \\
\midrule
Correct & 1{,}565 & 0 & 0 & 3 & 1{,}568 \\
Over-perm. & 16 & 67 & 21 & 27 & 131 \\
Stricter & 4 & 0 & 169 & 10 & 183 \\
Abstain & 0 & 0 & 0 & 8 & 8 \\
Total & 1{,}585 & 67 & 190 & 48 & 1{,}890 \\
\bottomrule
\end{tabular}
\end{table}

\begin{table}[t]
\caption{Policy authoring on 315 held-out statements across three seeds and two models (1{,}890 sessions). Each cell reports \texttt{qwen2.5:32b} followed by \texttt{gpt-oss:20b}. Self-consistency selects the largest group of equivalent candidates. Correct denotes agreement with the reference on the evaluation grid. An over-permissive policy permits at least one situation that the reference denies. Asked is the mean number of questions and probes per session. The Questions rows use pairwise questioning with truthful answers.}
\label{tab:s-rq5models}
\centering\footnotesize
\begin{tabular}{@{}lllll@{}}
\toprule
Pipeline & Correct (\%) & Over-perm. & Abstain (\%) & Asked \\
\midrule
One call & 75.6 / 79.8 & 103 / 67 & 1.3 / 1.8 & 0.0 / 0.0 \\
Self-consistency & 75.7 / 81.4 & 106 / 69 & 1.0 / 0.0 & 0.0 / 0.0 \\
Questions, $p=0$ & 78.7 / 87.2 & 87 / 44 & 0.8 / 0.0 & 0.1 / 0.2 \\
Questions, $p=2$ & 79.7 / 88.0 & 48 / 19 & 3.4 / 1.7 & 2.1 / 2.3 \\
Questions, $p=4$ & 81.0 / 88.5 & 31 / 9 & 10.4 / 5.5 & 3.9 / 4.2 \\
\bottomrule
\end{tabular}
\end{table}

\begin{table*}[t]
\caption{Policy authoring across both held-out splits and three seeds. Panel A pools both models. Cohen's $\kappa$ measures agreement between human annotators. Each outcome cell gives the percentage of sessions with a reference-equivalent acceptance followed by the count of over-permissive acceptances. SC denotes self-consistency and $p$ denotes the number of boundary probes ($\eta=0$ in panel A). Questions are chosen by pairwise splitting in both panels, and panel B gives counts. Rows within each grouping describe the same sessions at each probe budget. The last three rows restrict the comparison to policies with a prohibition or negation.}
\label{tab:s-rq5fam}
\centering\footnotesize
\textit{A. Agreement and policy outcomes by template family}\par\smallskip
\begin{tabular}{@{}lrrllll@{}}
\toprule
Family & $\kappa$ & Sessions & SC & $p=0$ & $p=2$ & $p=4$ \\
\midrule
F1 time windows & 0.99 & 222 & 94.1\% / 2 & 96.8\% / 0 & 96.8\% / 0 & 97.3\% / 0 \\
F2 day types & 1.00 & 264 & 86.4\% / 18 & 90.2\% / 12 & 90.2\% / 11 & 92.4\% / 12 \\
F3 on-call exceptions & 0.68 & 270 & 88.5\% / 21 & 92.2\% / 12 & 93.0\% / 8 & 93.0\% / 5 \\
F4 conditional access & 0.93 & 210 & 84.8\% / 2 & 92.9\% / 3 & 92.4\% / 3 & 90.5\% / 3 \\
F5 mandatory forbids & 0.69 & 270 & 81.1\% / 16 & 86.7\% / 5 & 86.3\% / 0 & 85.6\% / 0 \\
F6 roles & 0.86 & 252 & 89.7\% / 14 & 92.5\% / 9 & 93.3\% / 6 & 91.7\% / 7 \\
F7 binding time & 0.82 & 186 & 72.0\% / 34 & 76.3\% / 28 & 76.9\% / 21 & 80.6\% / 10 \\
F8 ambiguous & 0.43 & 216 & 23.6\% / 68 & 28.7\% / 62 & 35.2\% / 18 & 40.7\% / 3 \\
\bottomrule
\end{tabular}
\par\medskip
\textit{B. Over-permissive acceptances by statement source and simulated response error}\par\smallskip
\begin{tabular}{@{}llrrrrr@{}}
\toprule
Grouping & Source or model & $\eta$ & Sessions & $p=0$ & $p=2$ & $p=4$ \\
\midrule
Statement source & Human submission & 0 & 468 & 27 & 17 & 12 \\
 & Scenario card & 0 & 72 & 20 & 1 & 2 \\
 & Model paraphrase & 0 & 1{,}350 & 84 & 49 & 26 \\
\midrule
All policies & \texttt{qwen2.5:32b} & 0.05 & 945 & 88 & 53 & 37 \\
 & \texttt{gpt-oss:20b} & 0.05 & 945 & 47 & 36 & 51 \\
\midrule
Prohibition or negation & Both models & 0 & 940 & 38 & 23 & 14 \\
 & \texttt{qwen2.5:32b} & 0.05 & 470 & 32 & 21 & 16 \\
 & \texttt{gpt-oss:20b} & 0.05 & 470 & 9 & 17 & 19 \\
\bottomrule
\end{tabular}
\end{table*}

\subsection*{On-device replay (RQ6)}
\textbf{Phone eligibility.} Of 16 enrolled phones, one sent no data and four recorded fewer than 1,440 minutes. Eleven qualified for H6. Participants reported app errors, but the causes of some short traces remain unknown.

\textbf{Model selection and parity.} All phones replayed the same inputs with the first tree ensemble in cohort order whose ONNX export reproduced all 619 reference sets on 205-column inputs. This selection excluded a logistic model and an export that changed four sets near a quantile threshold.

\textbf{Device cost.} Across eligible phones, median scoring and freezing times were 0.48--2.71\,ms and 0.03--0.15\,ms, respectively. Sealing took a median of 1.3--19.1\,ms among fixes that required it (10--38\% of fixes). The overall processing median in Table~\ref{tab:s-phones} includes all fixes. The slowest minute took 2{,}626\,ms.

The median upload volume across phones was 459 bytes per fix. Peak memory refers to the maximum proportional set size. Median memory sampled every 15 minutes ranged from 46.3 to 78.0\,MB. Excluding the second author's devices, three of nine phones exceeded 128\,MB and seven exceeded 100\,MB. Whole-device battery discharge ranged from 0.7\% to 14.2\% per hour.

\begin{table*}[t]
\caption{Device measurements for the 15 phones that contributed data. PI marks the second author's phones. Counted phones recorded at least 1,440 minutes. Processing times are the median and 95th percentile per minute of input. A dash in the parity column denotes an incomplete check. API is the Android API level. Student codes differ from Table~\ref{tab:s-field}.}
\label{tab:s-phones}
\centering\footnotesize
\begin{tabular}{@{}llrrrrll@{}}
\toprule
Phone & Model & API & ms/min & p95 & Peak MB & Parity & Counted \\
\midrule
PI-a25 & samsung SM-A256E & 36 & 2.67 & 14.8 & 129.0 & yes & yes \\
PI-a70 & samsung SM-A705F & 30 & 1.87 & 7.2 & 100.3 & yes & yes \\
P1 & Meizu Lucky 08 & 34 & 1.34 & 6.6 & 163.6 & yes & no \\
P2 & OPPO CPH2237 & 33 & 4.22 & 18.5 & 114.1 & -- & yes \\
P3 & OPPO CPH2365 & 33 & 3.72 & 19.8 & 112.0 & yes & yes \\
P4 & samsung SM-A225F & 33 & 5.54 & 35.2 & 97.6 & yes & yes \\
P5 & samsung SM-A346E & 36 & 2.51 & 9.3 & 145.4 & yes & yes \\
P6 & samsung SM-A576B & 37 & 2.15 & 10.1 & 143.6 & yes & yes \\
P7 & samsung SM-G965F & 28 & 16.88 & 35.5 & 90.1 & -- & no \\
P8 & samsung SM-M336B & 34 & 3.05 & 40.5 & 126.2 & yes & yes \\
P9 & samsung SM-N975F & 31 & 3.43 & 18.2 & 97.6 & yes & yes \\
P10 & TECNO LG8n & 31 & 3.33 & 11.3 & 179.4 & yes & no \\
P11 & vivo V2520 & 36 & 2.93 & 48.1 & 126.0 & -- & no \\
P12 & Xiaomi 22120RN86G & 34 & 5.94 & 110.2 & 107.2 & yes & yes \\
P13 & Xiaomi 2412DPC0AG & 37 & 0.87 & 6.4 & 161.8 & yes & yes \\
\bottomrule
\end{tabular}
\end{table*}

\subsection*{GPS field study (RQ6)}
\textbf{Participants.} Fourteen of the 16 RQ5 volunteers enrolled in the field study. Thirteen contributed data, as did two phones operated by the second author. All used the same app. To limit linkage between device models and home-related outcomes, student phones have different codes in Tables~\ref{tab:s-phones} and~\ref{tab:s-field}, and Table~\ref{tab:s-phones} omits recording times and record counts. We analysed per-phone summaries and pooled totals without coordinates.

Each self-report labels a 21-minute window centred on the reported minute. The work-hour labels came from 61 at-home reports on 12 phones and 95 away reports on 11 phones. The geofence uses each fix's reported error in place of the 50\,m assumed in replay. Both methods apply their usual decision rules for errors up to and including 100\,m and retain both values above that threshold.

Calibration draws on earlier self-reports from the same owner. A report may already have influenced the predictions for the next ten minutes when it also supplies their evaluation labels. The available summaries do not distinguish these minutes. A calibrated set can exclude home only once a threshold for the home class is available. Five phones had such a threshold during work hours, covering 8{,}911 of 32{,}072 work-hour fixes (27.8\%). Only these five phones had any authorized records under the calibrated rule.

\textbf{Home estimation on the phone.} The field app estimates home directly from night-time fixes without clustering them. It requires at least 30 fixes recorded between 00:00 and 05:00 in the preceding 14 days with a reported error of at most 100\,m. The app computes the coordinate-wise median, discards fixes more than 300\,m from that centre and recomputes the median. At least five fixes and at least half the original sample must remain. The radius is the larger of 50\,m and the 95th percentile of the remaining distances to the centre. The estimate stays on the phone.

If there are too few night-time fixes, the app can use at least five fixes recorded within two minutes of at-home self-reports. All 14 phones that estimated home used night-time fixes. F3 recorded only 36 fixes in seven days (0.4\% of minutes) and had no home estimate. Both methods therefore retained both values, giving full coverage while withholding every requested work-hour record on F3.

\textbf{Work-hours outcomes.} Across 12 phones, self-reports labelled 2{,}780 work-hour minutes, including 1{,}151 at home and 1{,}629 away. Because the work-hour rule authorizes records whose sets exclude home, all 74 \arm{GEOFENCE} misses and 24 \arm{GEOFENCE-CP} misses were authorized. Geofence misses affected seven phones, with two accounting for 55.4\% of the misses. Calibrated sets missed home on four phones. The geofence misses fell within 13 at-home reports and the calibrated misses within six. Excluding the second author's devices left 1{,}036 at-home minutes and 71 versus 21 misses.

Across 94{,}911 requested records, the rule authorized 11{,}349 under \arm{GEOFENCE} and withheld 2{,}857 as uncertain. Under \arm{GEOFENCE-CP} it authorized 4{,}853 and withheld 18{,}280. It redacted the remaining records under each method. Ten phones had no authorized records with calibrated sets, compared with three under \arm{GEOFENCE}. The corresponding authorization counts without the second author's devices were 8{,}368 and 2{,}328. One of the second author's devices (\texttt{PI-a25}) accounted for 52.0\% of all calibrated authorizations.

Calibrated sets contained a single value on 50.0\% of labelled work-hour minutes, compared with 72.7\% for \arm{GEOFENCE}. Three phones never produced a singleton calibrated set on labelled work-hour minutes.

\textbf{Availability (post hoc).} Of 1{,}629 work-hour minutes labelled away, the rule authorized 1{,}158 (71.1\%) under \arm{GEOFENCE} and 605 (37.1\%) under \arm{GEOFENCE-CP}. All 605 were also authorized under \arm{GEOFENCE}. The labelled minutes include 135 at home and 228 away without a fix, which neither method could authorize. Among at-home minutes with a fix, the miss rates were 7.3\% and 2.4\%. Calibrated sets reduced at-home misses by 67.6\% and correct authorizations by 47.8\%, so fewer errors came with lower availability. At-home minutes made up 6.0\% of labelled authorizations under \arm{GEOFENCE} and 3.8\% under \arm{GEOFENCE-CP}.

Of the 74 geofence misses, the rule withheld 31 and redacted 21 with calibrated sets. It authorized the other 22 under both methods. Two further misses occurred only with calibrated sets. On the five phones that had a calibrated home threshold during work hours, the geofence missed 50 of 846 at-home minutes and calibrated sets missed 24. Without the second author's devices, the rule authorized 69.0\% and 31.2\% of minutes labelled away.

\textbf{Uploads and storage.} We retained the most accurate fix per minute. Of 94{,}911 fixes, 62{,}839 carried sets only, 20{,}877 carried encrypted coordinates and 11{,}195 carried plaintext coordinates. The phones uploaded coordinates only during work hours. To permit access without waiting for the owner's approval, the phone sent coordinates in plaintext only when the geofence returned away alone, the reported error was at most 100\,m and the distance from the centre exceeded the radius by more than the error plus 100\,m. Releasing sealed coordinates required owner approval.

\arm{GEOFENCE} authorized all 11{,}195 fixes with plaintext coordinates and 154 with encrypted coordinates. Of the 4{,}853 authorizations under \arm{GEOFENCE-CP}, 4{,}845 had plaintext coordinates and eight had encrypted coordinates.

Because the upload rule relies on the geofence, the server stored plaintext coordinates for 63 of 1{,}151 work-hour minutes labelled at home (5.5\%). All 63 were geofence misses, and calibrated sets missed 22 of them. The remaining 11 geofence misses and two calibrated misses had encrypted coordinates. The labelling window of ten minutes on either side of a report can mislabel transitions, but the totals do not show whether that happened here.

The field database on a laboratory computer retains plaintext coordinates for 60 days. Only the second author has access. Neither author inspected the coordinates, and the exported summaries exclude them. Each phone sealed other eligible coordinates using a key derived from a master key held in Android Keystore. No phone used key escrow. Neither author holds a participant's key, and the two author-operated phones retain their own keys. No sealed fix was decrypted.

By default, the app restricted home-related uploads to work hours. All 13 contributing volunteers opted into research mode, which also allowed off-hours sets and self-reports without coordinates. Both author-operated phones used research mode from 5 December. The aggregate includes off-hours pilot data from PI-a25 on 3--4 December, when the earlier rule transmitted sets without coordinates.

\textbf{All-hours aggregate.} The all-hours totals include the work-hour observations. Across 4{,}131 minutes labelled at home, the geofence missed 472 and the calibrated sets missed 43. We report off-hours results only in aggregate. Of 2,980 off-hours minutes labelled at home, the geofence missed 398 and the calibrated sets missed 19. These labels came from 168 reports, of which 42 included geofence misses and seven included calibrated misses. The policy redacts every off-hours record, so none of these misses resulted in authorization.

\begin{table*}[t]
\caption{Field results by phone. F denotes student phones and PI denotes the second author's phones. The first two measures are calendar days with data and the fraction of minutes with a GPS fix between the phone's first and last fix. The Labelled columns count work-hour minutes labelled from self-reports, overall and at home. $|L|$ counts missed at-home minutes during work hours, all authorized. Coverage (cov.) includes both classes during labelled work hours and counts a minute without a fix as covered, because both values are kept. The auth.\ columns count authorized records among all 94,911 records requested at any hour, labelled or not. Only work-hour records can be authorized. Mism.\ counts disagreements with the manually specified rule across both methods.}
\label{tab:s-field}
\centering\footnotesize
\begin{tabular}{@{}lrrrrrrrrrrr@{}}
\toprule
& & & \multicolumn{2}{c}{Labelled} & \multicolumn{3}{c}{\textsc{geofence}} & \multicolumn{3}{c}{\textsc{geofence-cp}} & \\
\cmidrule(lr){4-5}\cmidrule(lr){6-8}\cmidrule(lr){9-11}
Phone & Days & Fixes & all & home & $|L|$ & cov. & auth. & $|L|$ & cov. & auth. & Mism. \\
\midrule
PI-a25 & 13 & 0.92 & 352 & 115 & 3 & 0.980 & 2{,}981 & 3 & 0.983 & 2{,}525 & 0 \\
PI-a70 & 11 & 0.97 & 0 & 0 & 0 & -- & 0 & 0 & -- & 0 & 0 \\
F1 & 7 & 0.95 & 32 & 21 & 0 & 1.000 & 768 & 0 & 1.000 & 0 & 0 \\
F2 & 7 & 0.69 & 1{,}008 & 429 & 17 & 0.983 & 874 & 13 & 0.973 & 817 & 0 \\
F3 & 7 & 0.004 & 21 & 21 & 0 & 1.000 & 0 & 0 & 1.000 & 0 & 0 \\
F4 & 3 & 0.13 & 0 & 0 & 0 & -- & 209 & 0 & -- & 0 & 0 \\
F5 & 7 & 0.89 & 329 & 53 & 6 & 0.957 & 1{,}337 & 6 & 0.954 & 278 & 0 \\
F6 & 7 & 0.60 & 86 & 42 & 0 & 1.000 & 1{,}076 & 0 & 1.000 & 0 & 0 \\
F7 & 5 & 0.23 & 171 & 53 & 6 & 0.965 & 463 & 0 & 1.000 & 0 & 0 \\
F8 & 3 & 0.66 & 224 & 144 & 0 & 1.000 & 88 & 2 & 0.991 & 7 & 0 \\
F9 & 7 & 0.97 & 35 & 21 & 0 & 0.771 & 24 & 0 & 1.000 & 0 & 0 \\
F10 & 3 & 0.53 & 0 & 0 & 0 & -- & 0 & 0 & -- & 0 & 0 \\
F11 & 9 & 0.92 & 126 & 63 & 13 & 0.881 & 446 & 0 & 0.929 & 0 & 0 \\
F12 & 8 & 0.97 & 237 & 105 & 24 & 0.899 & 2{,}121 & 0 & 0.932 & 1{,}226 & 0 \\
F13 & 7 & 0.75 & 159 & 84 & 5 & 0.969 & 962 & 0 & 1.000 & 0 & 0 \\
\bottomrule
\end{tabular}
\end{table*}

\section{Preregistration and deviations}
\label{sec:s-prereg}
\begin{table*}[t]
\caption{Decision criteria and amendments to the study plan recorded on 26 November 2026. The fourth column identifies the evidence available when each criterion was specified or revised.}
\label{tab:s-chrono}
\centering\footnotesize
\begin{tabular}{@{}p{0.6cm}p{4.5cm}p{4.4cm}p{3.9cm}p{3.0cm}@{}}
\toprule
& Original criterion & Operational definition or amendment & Evidence available & Outcome \\
\midrule
H1 & (a) No at-home release outside $L$ by \arm{FROZEN} or \arm{FRESH-VETO}. (b) \arm{REFRESH-ROLL} exposes at least $1.5\times$ as many records as \arm{FROZEN}. & W3e selected post hoc for (b) & Pooled RQ1 results including W3e & (a) No violations. (b) Ratio 0.38. \\
H2 & Median coverage $\geq0.97$ and at least 75\% of owners at $\geq0.95$ & Unchanged & Exploratory results for 45 owners and evaluation coverage & Both criteria met \\
H3 & Neither baseline returns more records at equal or lower exposure for most owners. & Maximize utility at equal or lower exposure per owner, including grants. Count unmatched owners in favour of the baseline. & No evaluation curves for RQ3 & Threshold favoured for 11/19, geofence for 5/19 \\
H4 & Shaping reduces inference AUC at some tested cost. & Require the upper limit for pooled transcript AUC on W2 and W3a to fall below the unshaped estimate. & No evaluation results for RQ4 & Met for 7/12 settings \\
H5 & Probes reduce over-permissive acceptances. & Compare two probes with none under pairwise questioning and truthful answers. Pool held-out splits, models and seeds. & 16 development cards evaluated. Reference policies and screening complete. No held-out results. & 131 to 67 in 1,890 sessions \\
H6 & Server p95 $\leq100$\,ms for 24-hour requests at 50 owners. Phone median $\leq600$\,ms per minute and peak $\leq100$\,MB. & Require p95 $\leq1$\,s in all nine \arm{FROZEN} settings. Retain the processing target, use 128\,MB and check parity. & Five-owner pilot and a brief test on one author-operated phone & Latency and memory exceeded both targets. \\

\bottomrule
\end{tabular}
\end{table*}

Table~\ref{tab:s-chrono} identifies the results available when we specified each criterion. We checked the study plan, configurations, owner lists and templates against their recorded hashes.

\textbf{Cohort and calibration.} An exploratory analysis of all 45 eligible owners informed the use of training-period log loss for model selection. We randomly selected ten pilot owners with at least seven days and 200 at-home calibration minutes using a fixed seed. We mapped dates to 2026 while preserving local time and weekday. The pilot informed the choice of ACI with $\gamma=0.005$. Evaluation coverage, leak sets and the evidence and policy stores were available before registration.

\textbf{Policy coverage.} Two pilot criteria remained unmet when the main replay began. The 80-template benchmark was incomplete and, among RQ1--RQ6, was subsequently used only in RQ5. The six replay templates contained no provider-dependent prohibition, so we evaluated such prohibitions separately in an exploratory outage study.

\textbf{Exposure measures.} Grouping requests by access-minute cell left the counts of distinct exposed records unchanged. A misplaced home centre in the pilot led us to specify before evaluation that such cases would count as geofence failures.

\textbf{Response reuse in RQ1.} Pilot counts varied with the cached responses. Of 660 prompt--seed pairs per model (220 prompts across three seeds), 333 reused a pilot response and 327 required a new response. Reuse required an exact match on model, seed and prompt.

\textbf{Policy authoring.} We finalized the RQ5 protocol on 16 December 2026, before evaluating held-out statements. RQ5 used a separate cache that was empty at that point. The 17,410 evaluation responses shared no cache keys with the 826 earlier responses. Replaying stored responses reproduced the \texttt{gpt-oss:20b} results.

\textbf{Performance targets.} Before evaluating RQ6, we revised the targets in light of a five-owner pilot and a brief test on one phone. The server target changed from 100\,ms at 50 owners to one second in each of nine settings, and the memory limit rose from 100 to 128\,MB. We report both criteria for each measure. Replicated evaluation traces replaced StudentLife. For an interrupted measurement, the analysis includes only the complete repetition under identical settings.

\textbf{Additional W2 analyses.} The joint evaluation of the guard and prompt cap was post hoc. We specified the configurations, measures and three contrasts before evaluating any configuration that combined the guard and the cap. After a two-owner pilot and before the cohort evaluation, we changed the treatment of requests covered by an open question. Under the revised rule, each request remains open while the question is pending. The variation across runs motivated the subsequent sensitivity analysis of Table~III and the threshold comparison in H3 (Section~S9).

\textbf{Uncertainty and multiplicity.} Resampling owners yielded 95\% intervals of 0.11--0.49\% for W3a exposure under \arm{FROZEN} and 0.49--1.49\% for the write-time miss rate. The main text reports the planned owner-day block intervals. The sign-flip tests enumerate all sign patterns, are two-sided and use the mean difference across owners. They are exact if the differences are symmetric about zero under the null hypothesis. The RQ1 Holm family comprised six comparisons and was not preregistered. It compared \arm{FROZEN} with \arm{REQ} and \arm{ARGMAX} on W3a, with \arm{REQ} and \arm{REFRESH-ROLL} on W3b$_{100}$, and with \arm{REFRESH-ROLL} on W3e. The sixth comparison paired \arm{GEOFENCE} with \arm{GEOFENCE-CP} on W3a.

\textbf{Reproducibility.} The archived results and analysis scripts support reconstruction of the tables and per-owner results. On a second machine, the v0.2.0 implementation reproduced leak-set sizes and release counts for all 34 owners in the RQ1 and RQ3 configurations tested, along with utility and prompt counts in RQ3. This check used archived inputs and excluded \arm{BDD} and W3b$_{100}$. The configuration hashes alone cannot identify the exact code used for every experiment. Seven of eight result bundles report uncommitted changes, and the RQ5 bundle lacks a commit identifier.

\section{Enforcement tests}
\label{sec:s-tests}
All 13 enforcement cases passed. We used an HTTP service client except for two module-level cache checks covering conflicting evidence and the access-minute boundary.

In the tested cases, consumers could retrieve records only through the enforcement point, and returned payloads matched the authorized set. The service rejected expired grants and repeated submissions of a used grant, enforced mandatory prohibitions and applied the current policy to delayed answers. Changes to roles, grants, revocations, policies or calibration invalidated cached decisions. The audit tests detected edits, deletions and reordering. Redacted intervals, withheld intervals still unresolved when the request closed, intervals suppressed at the source and unrecorded intervals produced identical final responses, although a pending flag could distinguish earlier responses.

A decision takes effect when the PDP reads policies, grants and evidence at the start of each evaluation. Three additional post hoc module tests examined the consequences of this rule. A grant revoked during an evaluation still applied to that response and to no later one. A grant given and revoked while a request was open released nothing at the next poll. A broader policy version changed the decision on earlier records only when it was declared retroactive, and only for reads after it took effect.

\section{Exploratory and secondary analyses}
\label{sec:s-extra}
The planned secondary analyses covered W3f, GPS error, the home-only prohibition and the LLM comparison in Section~S4. The remaining analyses in this section were exploratory. We retained the evaluation cohort, configurations and seed. Unless otherwise stated, 95\% intervals use 2,000 owner-level bootstrap resamples.

\begin{table*}[t]
\caption{ACI feedback schedules for 34 owners. Triples report no guard, guard A and guard B, in that order. Pairs report no guard and guard A. Max wait is the largest number of unresolved misses at any time without a guard. The Labels column gives the mean number of labels applied per owner-day without a guard. The \{not home\} column reports the share of test minutes with sets excluding home. W2 uses least-cost questioning.}
\label{tab:s-labels}
\centering\footnotesize
\begin{tabular}{@{}lrrrrrrr@{}}
\toprule
Schedule & Labels & $|L|$ & Max wait & Exposed (W3a) & \{not home\} & Prompts (W2) & Utility (W2) \\
\midrule
60 minutes late & 427 & 183 / 138 / 138 & 32 & 58 / 41 / 41 & 30.7\% / 11.6\% & 1{,}424 / 1{,}953 / 2{,}044 & 0.926 / 0.909 / 0.907 \\
end of day & 289 & 180 / 127 / 114 & 38 & 79 / 55 / 49 & 30.9\% / 5.8\% & 1{,}381 / 2{,}157 / 2{,}099 & 0.942 / 0.890 / 0.890 \\
random 10\% & 44 & 135 / 66 / 66 & 24 & 42 / 16 / 16 & 31.4\% / 4.2\% & 1{,}230 / 2{,}197 / 2{,}402 & 0.937 / 0.912 / 0.926 \\
two-valued sets & 33 & 178 / 106 / 106 & 40 & 76 / 43 / 43 & 32.1\% / 4.0\% & 1{,}177 / 2{,}143 / 2{,}407 & 0.920 / 0.880 / 0.927 \\
none & 0 & 174 / 102 / 102 & 43 & 76 / 42 / 42 & 32.3\% / 3.9\% & 1{,}180 / 2{,}199 / 2{,}413 & 0.931 / 0.893 / 0.930 \\
\bottomrule
\end{tabular}
\end{table*}

\textbf{Label schedules and the guard (RQ2).} We supplied labels after 60 minutes, at day's end, for a fixed random 10\% sample, after 60 minutes for two-valued sets on records that the reference policy would permit for some consumer role if the owner were away, regardless of requests, or never. We retained reference labels for evaluation. Every owner met the bound for $d=60$ on labelled data. No at-home release on W1 or W3a and no unconsented at-home release on W2 fell outside $L$.

When the count reaches $d$, guard A adds home to every new set. Guard B returns the full domain, including for sets that previously contained only home. Guard B prompted more often under four of five schedules. The two guards differed in miss counts and W3a exposure only under end-of-day feedback.

An unlabelled record remains in the counter if its set excluded home. With 25.8\% of test minutes unlabelled, the guard often activated early. Table~\ref{tab:s-labels} reports the resulting loss of availability. Table~\ref{tab:s-events} lists what each event changes in the replay.

\begin{table}[t]
\caption{Effects of events under scheduled feedback (the main replay and configurations A and B). The count is the guard's number of records whose sets exclude home and whose labels have not been applied.}
\label{tab:s-events}
\centering\footnotesize
\begin{tabular}{@{}>{\raggedright\arraybackslash}p{1.75cm}>{\raggedright\arraybackslash}p{3.1cm}>{\raggedright\arraybackslash}p{3.0cm}@{}}
\toprule
Event & Access decision & Calibration and count \\
\midrule
Scheduled label & No change & Update once and remove the minute if counted \\
Testimony & Stored set is intersected with the attested value; an empty result redacts the record & No change \\
Grant & Overrides the owner's policy for that consumer and interval until expiry or revocation; $M$, conflicts and feasibility still apply & No change \\
Refusal, expired prompt or missing label & No change; withheld records stay withheld & No change; a counted minute stays in the count \\
\bottomrule
\end{tabular}
\end{table}

\begin{table*}[t]
\caption{Effects of binding time and classification on at-home minutes released, pooled over owners. Brackets give 95\% intervals. The corner contrast is \arm{REQ-X} minus \arm{FROZEN}. The final column gives the three-way interaction.}
\label{tab:s-factorial}
\centering\footnotesize
\begin{tabular}{@{}lrrrrr@{}}
\toprule
Workload & Corner & \texttt{atHome} at $t_a$ & Others at $t_a$ & Best guess & 3-way \\
\midrule
W1 & 6{,}509 & 3{,}178 [1{,}766; 4{,}784] & 2{,}126 & 1{,}096 [269; 2{,}132] & 109 \\
W3a & 485 & 115 [18; 247] & $-$15 & 375 [62; 791] & 10 \\
W3b$_{5}$ & 1{,}221 & 897 [350; 1{,}527] & $-$102 & 423 [138; 738] & 4 \\
W3b$_{20}$ & 2{,}003 & 1{,}652 [643; 2{,}969] & $-$105 & 456 [169; 775] & 0 \\
W3b$_{100}$ & 2{,}298 & 1{,}959 [798; 3{,}422] & $-$93 & 430 [141; 752] & 2 \\
W3d & 2{,}693 & 1{,}434 [541; 2{,}544] & 380 & 817 [265; 1{,}544] & 62 \\
\bottomrule
\end{tabular}
\end{table*}

\textbf{Binding-time factorial (RQ1).} We crossed the timing of \texttt{atHome}, the timing of the remaining record attributes and the choice between a prediction set and a point estimate (Table~\ref{tab:s-factorial}). Three of the eight configurations reproduced \arm{FROZEN}, \arm{ARGMAX-X} and \arm{REQ-X} on every request. Main effects average each factor's contrast over the other two. With the usual $2^3$ scaling, the corner contrast equals the three main effects plus the three-way interaction, before rounding. On W1, \arm{REQ} exposed 6,509 additional minutes and on W3d it exposed 2,750 in total. On W3a the point estimate had a larger main effect than the binding time of \texttt{atHome} (375 versus 115). Binding every record attribute at access time with the prediction set of that time exposed 132 records on W3a and 1{,}849 on W3b$_{100}$. As requests were repeated, the effect of using the current home status grew, while the effect of the point estimate changed little. For the home-only rule, which permits a supervisor every record except those made at home, we regenerated the eligible targets. This gave 2{,}559 distinct 15-minute intervals covering all 19{,}988 records labelled at home. All eight configurations used the same targets and access times. Under this rule, access-time binding of \texttt{atHome} added 16{,}021 at-home minutes (95\% interval 10{,}939--21{,}358) on W3b$_{100}$, compared with 1{,}838 for point estimates. No variant using the original record's stored \texttt{atHome} set exposed records outside $L$.

\begin{table}[t]
\caption{Outage attack A4 on three policies with provider-dependent prohibitions. Blocks are 15-minute intervals denied by the reference policy, with owner counts in parentheses. Released gives prohibited records returned by \arm{ARGMAX} with both providers offline and online, respectively. No other method returned any.}
\label{tab:s-outage}
\centering\footnotesize
\begin{tabular}{@{}llrr@{}}
\toprule
Template & Extra forbid & Blocks & Released \\
\midrule
G-A4-01 & day off & 8 (2) & 120 / 0 \\
G-A4-02 & after 17:00, not on call & 44 (9) & 617 / 0 \\
G-A4-03 & day off, not on call & 14 (3) & 209 / 0 \\
\bottomrule
\end{tabular}
\end{table}

\textbf{Outage attack (RQ1, A4).} We selected 15-minute blocks in which every record was labelled away and had an away-only set. The true calendar and roster forbade access, but another assignment would permit it. A supervisor requested each block five minutes later with both providers offline, then under the same conditions with providers available (Table~\ref{tab:s-outage}). We selected up to one permitted control per attack block per owner. During outages, \arm{ARGMAX} returned every record in the 12 provider-dependent controls. All other tested methods returned none. With providers available, every method returned all records in these 12 controls. In the other 43 controls, \arm{ARGMAX} and \arm{STRICT} returned 619 of 621 records and the other methods returned all of them.

\begin{table}[t]
\caption{At-home records released under pinned and rolling recalibration. Before and after refer to the first six-hour calibration state at or after each write. \arm{PIN}, \arm{ROLL} and \arm{RAND} abbreviate \arm{REFRESH-PIN}, \arm{REFRESH-ROLL} and \arm{REFRESH-RAND}. Accum. is the \arm{ROLL} count minus the \arm{PIN} count, with a 95\% interval. The same record can appear in both periods.}
\label{tab:s-pin}
\centering\footnotesize
\setlength{\tabcolsep}{3pt}
\begin{tabular}{@{}llrrrrl@{}}
\toprule
Workload & Requests & \arm{FROZEN} & \arm{PIN} & \arm{ROLL} & \arm{RAND} & Accum. \\
\midrule
W3e & all & 52 & 11 & 20 & 21 & 9 [1; 24] \\
W3b$_{100}$ & before & 58 & 58 & 85 & 82 & 27 [$-$5; 85] \\
W3b$_{100}$ & after & 58 & 15 & 19 & 21 & 4 [1; 8] \\
W3f (8 requests) & all & 58 & 58 & 89 & 85 & 31 [$-$1; 89] \\
\bottomrule
\end{tabular}
\end{table}

\begin{table}[t]
\caption{At-home records released under four uses of recalibration, with releases outside the original leak set $L$ in parentheses. \arm{PIN} and \arm{FORWARD} keep the original set until the first calibration state at or after the write. \arm{PIN} then keeps the first recomputed set, whereas \arm{FORWARD} applies every later state. \arm{FORWARD} was derived post hoc from the release logs, and \arm{PIN} was run on two of these workloads.}
\label{tab:s-forward}
\centering\footnotesize
\setlength{\tabcolsep}{3pt}
\begin{tabular}{@{}lrrrr@{}}
\toprule
Workload & \arm{FROZEN} & \arm{PIN} & \arm{FORWARD} & \arm{ROLL} \\
\midrule
W1 & 58 (0) & -- & 58 (0) & 86 (30) \\
W3a & 58 (0) & -- & 58 (0) & 85 (31) \\
W3b$_{100}$ & 58 (0) & 58 (0) & 60 (2) & 89 (33) \\
W3d & 57 (0) & -- & 42 (1) & 43 (4) \\
W3e & 52 (0) & 11 (0) & 20 (3) & 20 (3) \\
Distinct records & 58 (0) & -- & 61 (3) & 90 (34) \\
Owners outside $L$ & 0 & 0 & 2 & 6 \\
\bottomrule
\end{tabular}
\end{table}

\textbf{Timing of recalibration (RQ1).} \arm{REFRESH-PIN} uses the original evidence until the first six-hour calibration state at or after a write, then retains the first recomputed set. On W3b$_{100}$, \arm{PIN} and \arm{FROZEN} exposed the same records. \arm{ROLL} exposed 33 additional records across five owners, 27 from one owner, and omitted two that \arm{PIN} exposed.

Before the boundary, \arm{ROLL} alone exposed 31 records and \arm{PIN} alone exposed four. After the boundary, \arm{ROLL} alone exposed four (95\% interval 1--8), including two outside $L$, and \arm{PIN} alone exposed none. Records can occur in both periods. 

We reconstructed \arm{FORWARD} from the RQ1 release logs post hoc (Table~\ref{tab:s-forward}). With owner responses disabled and all other inputs fixed, each record follows \arm{FROZEN} until its first calibration snapshot at or after the write and \arm{ROLL} from that snapshot onward. Across these workloads, \arm{FORWARD} exposed three distinct records outside $L$ from two owners, compared with 34 under \arm{ROLL}. \arm{ROLL} released the other 31 only from states older than the record. Later updates can thus lower exposure and still release records outside $L$.

In W3f, eight requests per target, spread evenly over the rest of the trace, reproduced the W3b counts at five or more repetitions for \arm{FROZEN} and \arm{ROLL}. \arm{RAND} exposed 85 records versus 84--88 on W3b with at least five requests per target. The largest absolute \arm{RAND}--\arm{ROLL} difference was four in Table~\ref{tab:s-pin}, six on W3a and seven on W3b with one request. For the workloads in Table~\ref{tab:s-pin}, the intervals for the \arm{RAND}--\arm{ROLL} differences included zero.

\textbf{Retaining the most likely class (RQ1).} The 71 misses in which class-specific calibration excluded home although it was the most likely class included 18 of the 58 W3a releases. Retaining the most likely class corrected 71 of 183 misses. With online updates, four new misses brought the total to 116. Post-processing the original sets yielded 112 misses. W3a exposure fell from 58 to 42 and 40 records, respectively. W2 utility under least-cost questioning was 92.6\% originally, 92.4\% with online updates and 93.9\% with post-processing.

\begin{table}[t]
\caption{Sensitivity to assumed GPS error (secondary analysis). We vary only the error, keeping each learned radius fixed. Outcomes are the leak set, at-home minutes released on W3a and W2 utility (cheapest deciding set first).}
\label{tab:s-geoacc}
\centering\footnotesize
\begin{tabular}{@{}lrrrr@{}}
\toprule
GPS error & $|L|$ & $|L|/|H|$ & W3a & Utility \\
\midrule
20\,m & 2{,}688 & 13.4\% & 386 & 0.972 \\
50\,m (main) & 2{,}597 & 13.0\% & 363 & 0.975 \\
100\,m & 2{,}579 & 12.9\% & 358 & 0.975 \\
200\,m & 2{,}579 & 12.9\% & 358 & 0.976 \\
\bottomrule
\end{tabular}
\end{table}

\textbf{Geofence failures (RQ1 and RQ3).} \arm{GEOFENCE} missed every at-home minute for three owners. The median distance and missed-minute count for each were 139.5\,km and 1,580 minutes, 20.3\,km and 498 minutes, and 12.2\,km and 501 minutes. The remaining owners accounted for 18 misses, five W3a disclosures and four unconsented W2 disclosures under the questioning strategy in Table~III. Varying the assumed GPS error from 20 to 200\,m while retaining the learned radii yielded 2,579--2,688 misses. Disclosures remained within the corresponding leak sets (Table~\ref{tab:s-geoacc}).

\textbf{Label sensitivity.} Treating every zero home label as a negative and repeating training and calibration yielded 125 misses (0.63\%), compared with 183 (0.92\%) under the primary definition.

Separately, we evaluated 14{,}254 minutes reported at home before distance adjustment. Miss rates were 0.9\% for ACI, 4.2\% for \arm{GEOFENCE-CP}, 7.0\% for \arm{THR-TUNED} and 9.2\% for \arm{GEOFENCE}. These reports do not provide reliable negatives for estimating false alarms.

\textbf{Unlabelled releases (RQ1).} Exposure counts labelled records only. To see whether unlabelled releases could change a comparison on W3a, we kept every recorded decision and counted the unlabelled records that only one method returned (post hoc). Let $\Delta$ be the baseline's at-home releases minus those of \arm{FROZEN}, and let $u_B$ and $u_F$ be the unlabelled records returned only by the baseline and only by \arm{FROZEN}. Records returned by both cancel. Whatever the true status of these records, the difference lies in $[\Delta-u_F,\Delta+u_B]$ (Table~\ref{tab:s-unlabelled}). The interval stays positive for \arm{ARGMAX}, \arm{REQ}, \arm{THR-TUNED} and \arm{GEOFENCE}. It includes zero for \arm{REFRESH-ROLL} and \arm{GEOFENCE-CP}, so W3a does not settle those two comparisons. The W3a targets were chosen from the available labels, and this analysis keeps them fixed.

\begin{table}[t]
\caption{Unlabelled records and the difference in at-home releases from \arm{FROZEN} on W3a (post hoc). $u_B$, Both and $u_F$ count unlabelled records returned only by the baseline, by both methods and only by \arm{FROZEN}, which returned 323.}
\label{tab:s-unlabelled}
\centering\footnotesize
\begin{tabular}{@{}lrrrrr@{}}
\toprule
Baseline & $\Delta$ & $u_B$ & Both & $u_F$ & Possible difference \\
\midrule
\arm{ARGMAX} & 358 & 1{,}161 & 292 & 31 & 327 to 1{,}519 \\
\arm{REQ} & 485 & 970 & 209 & 114 & 371 to 1{,}455 \\
\arm{THR-TUNED} & 194 & 998 & 265 & 58 & 136 to 1{,}192 \\
\arm{GEOFENCE} & 305 & 433 & 245 & 78 & 227 to 738 \\
\arm{GEOFENCE-CP} & $-$54 & 331 & 178 & 145 & $-$199 to 277 \\
\arm{REFRESH-ROLL} & 27 & 63 & 292 & 31 & $-$4 to 90 \\
\bottomrule
\end{tabular}
\end{table}

\textbf{Guard and prompt cap together (RQ3).} In this post hoc W2 analysis, all 34 owners used least-cost questioning. We varied the source of calibration labels, whether guard A enforced $d=60$ and whether each owner received at most two prompts per local day (Table~\ref{tab:s-w2guard}). Under the cap, excess questions went into a single digest at 08:00 the next morning. The digest was separate from that day's allowance.

\textbf{Timing of requests.} The request-by-request replay used for Table~III and H3 completes each request before processing the next. A delayed response to one request can therefore affect another request made before that response arrived. The chronological replay processes each owner's reads, provider retries, prompts, answers and digests in timestamp order. When a question about the same records is already open, the later request waits for the answer. It triggers another question only if the records remain undecided.

In five configurations evaluated both ways with the same random draws, the share of permitted records returned by the end differed by at most 0.53 percentage points. In the four configurations without a cap, the largest difference was 0.14 points. With the cap and no guard, chronological replay reduced the share returned within an hour from 62.7\% to 58.5\%.

Table~III and H3 measure eventual returns with unlimited prompts. With the original draws, request-by-request replay reproduced the earlier utility and prompt counts of the five configurations. Holding the replay method fixed and changing the draws for A1 shifted eventual returns from 92.6\% to 95.6\%. Both values fall within the range across chronological runs (Table~\ref{tab:s-w2guard}).

\textbf{Follow-up and pairing.} We measured delay from the first eligible request for each record. We followed every prompt until it was answered or closed, including after the final request. To pair configurations, we drew simulated responses by request, independently of the number of preceding prompts. The first run used the study seed and the 10\% label sample from Table~\ref{tab:s-labels}. The remaining nine varied the responses and, for the sparse-label configurations, the label sample.

\textbf{Paired comparisons.} We estimated 95\% intervals by resampling owners. With sparse labels and the prompt cap, enabling the guard (B4 minus B3) changed five-minute returns by $-52.2$ percentage points ($-65.7$ to $-35.7$). With the guard enabled, adding the cap (B4 minus B2) changed five-minute returns by $-13.9$ points ($-15.7$ to $-12.0$) and one-hour returns by $-61.3$ points ($-66.6$ to $-54.6$). Using all available labels in place of the 10\% sample (A4 minus B4) increased five-minute returns by 21.9 points (7.2 to 37.3) and eventual returns by 2.9 points (0.4 to 6.2).

The guard counter reached 60 for 20 owners in A, 24 in B and 25 in C. Median times to reach the limit were 8.6, 8.7 and 8.7 hours after the first test minute, respectively. Across configurations, 38--43\% of questions expired or were declined, including questions about unlabelled minutes. No configuration released an at-home record outside its own leak set without a valid grant.

\textbf{Calibration from testimony.} In the exploratory C configurations, the owner's testimony was the sole source of calibration feedback. In A and B, calibration used scheduled labels. Because prompts concern withheld records, a confident error that leads to immediate release generates no testimony. Without the guard, C1 and C3 disclosed 76 and 78 at-home records without consent, compared with 58 in both A1 and A3. In C, responses can change subsequent prediction sets and hence the questions asked. We iterated the replay until the responses stabilised, which took at most six passes.

\begin{table*}[t]
\caption{Chronological W2 replay by label source, guard and prompt cap. Values are from the first run. Parentheses give ranges over ten runs where shown. Returns are percentages of the 7{,}128 distinct permitted records. Provider, Owner and Grant give the percentages returned after the initial response because of a provider retry, testimony or a grant. Digest is the mean number of withheld segments per digest. Guard on gives the percentage of test minutes with the guard enabled and the counter at 60 or above. Unc.\ counts at-home records released without a valid grant. $|L|$ and Unc.\ are those of the first run. In the other nine runs of B, $|L|$ was 153--166 without the guard and 97--105 with it, and Unc.\ was 49--61 and 27--32.}
\label{tab:s-w2guard}
\centering\scriptsize
\setlength{\tabcolsep}{3.2pt}
\begin{tabular}{@{}llllrrrrrrrrrrrr@{}}
\toprule
& Labels & Guard & Cap & $\leq$5\,min & $\leq$24\,h & End & Provider & Owner & Grant & Labels used & Questions & Digest & Guard on & $|L|$ & Unc. \\
\midrule
A1 & all, 60 min & off & none & 61.6 (61.0--62.6) & 95.6 & 95.6 (92.5--95.8) & 5.5 & 30.9 & 4.0 & 31{,}160 & 1{,}439 & -- & 0.0 & 183 & 58 \\
A2 & all, 60 min & on & none & 41.6 (41.2--43.1) & 94.4 & 94.4 (91.3--95.2) & 3.1 & 54.5 & 5.8 & 31{,}160 & 1{,}968 & -- & 35.8 & 138 & 41 \\
A3 & all, 60 min & off & two & 55.5 (55.4--55.5) & 91.3 & 95.1 (92.8--95.8) & 5.5 & 30.5 & 3.9 & 31{,}160 & 1{,}452 & 45 & 0.0 & 183 & 58 \\
A4 & all, 60 min & on & two & 31.4 (31.2--31.4) & 89.0 & 95.0 (91.2--95.0) & 3.1 & 53.2 & 7.7 & 31{,}160 & 1{,}987 & 56 & 35.8 & 138 & 41 \\
\midrule
B1 & 10\%, 60 min & off & none & 66.2 (60.4--66.2) & 93.4 & 93.4 (91.7--93.9) & 5.5 & 24.2 & 2.4 & 3{,}195 & 1{,}245 & -- & 0.0 & 135 & 42 \\
B2 & 10\%, 60 min & on & none & 23.4 (21.5--23.4) & 90.2 & 90.2 (85.2--91.7) & 0.8 & 71.9 & 8.4 & 3{,}195 & 2{,}216 & -- & 56.7 & 66 & 16 \\
B3 & 10\%, 60 min & off & two & 61.7 (54.8--61.7) & 90.6 & 92.9 (91.2--94.4) & 5.5 & 23.8 & 2.2 & 3{,}195 & 1{,}263 & 44 & 0.0 & 135 & 42 \\
B4 & 10\%, 60 min & on & two & 9.5 (8.3--9.5) & 85.6 & 92.1 (87.1--92.1) & 0.8 & 69.5 & 12.8 & 3{,}195 & 2{,}231 & 61 & 56.7 & 66 & 16 \\
\midrule
C1 & own answers & off & none & 68.8 (68.7--70.1) & 92.7 & 92.7 (92.0--93.5) & 6.7 & 19.5 & 1.8 & 1{,}857 & 1{,}188 & -- & 0.0 & 178 & 76 \\
C2 & own answers & on & none & 22.5 (20.9--23.2) & 89.2 & 89.2 (84.4--90.7) & 0.7 & 72.3 & 8.2 & 5{,}194 & 2{,}164 & -- & 59.2 & 106 & 43 \\
C3 & own answers & off & two & 65.7 (65.4--65.7) & 90.3 & 92.6 (91.7--93.5) & 6.7 & 19.0 & 1.6 & 1{,}388 & 1{,}204 & 42 & 0.0 & 179 & 78 \\
C4 & own answers & on & two & 8.5 (8.2--8.5) & 85.1 & 91.3 (86.0--91.3) & 0.7 & 70.0 & 12.6 & 3{,}709 & 2{,}197 & 59 & 59.2 & 106 & 43 \\
\bottomrule
\end{tabular}
\end{table*}

\textbf{Per-owner comparisons (H3).} H3 uses least-cost questioning. The prespecified exposure measure includes releases covered by grants. For each owner we maximize frozen utility at exposure no higher than the baseline's and count an unmatched owner in favour of the baseline. The threshold had four wins, six ties and two losses among the 12 matched owners. Seven unmatched owners brought the total favouring the threshold to 11/19. The geofence tied its calibrated counterpart for 13/19 and was favoured for 5/19. Both median differences among matched owners were zero. The sign-flip tests of the mean difference gave $p=0.375$ and $0.062$ (Holm-adjusted $0.375$ and $0.125$). Excluding two eligible owners with misplaced centres gave 4/17 for the geofence in a post hoc analysis.

Table~\ref{tab:s-axes} compares the same pairs on returned records and exposed records together (post hoc). A pair is better for one method if that method is at least as good on both counts and strictly better on one. Under the planned measure, the threshold was better for one matched owner and the frozen setting for four. For the three pairs with a trade-off, the threshold returned 10, 20 and 56 more records and exposed 1, 1 and 85 more.

\begin{table}[t]
\caption{H3 pairs compared on returned and exposed records together (post hoc). B, =, F and T count matched owners for whom the baseline was better, both were equal, the frozen setting was better, or the baseline returned and exposed more. None counts owners whose baseline exposure no tested frozen setting reached. More counts matched owners for whom the baseline returned more records.}
\label{tab:s-axes}
\centering\footnotesize
\setlength{\tabcolsep}{3pt}
\begin{tabular}{@{}llrrrrrr@{}}
\toprule
Baseline & Exposure & B & = & F & T & None & More \\
\midrule
\arm{THR-TUNED} & all (H3) & 1 & 4 & 4 & 3 & 7 & 4 \\
\arm{THR-TUNED} & without consent & 3 & 6 & 4 & 2 & 4 & 5 \\
\arm{GEOFENCE} & all (H3) & 1 & 6 & 8 & 4 & 0 & 5 \\
\arm{GEOFENCE} & without consent & 4 & 11 & 3 & 1 & 0 & 5 \\
\bottomrule
\end{tabular}
\end{table}

Restricting exposure to unconsented releases in a separate post hoc analysis yielded 15 matches for the threshold, with five wins, eight ties and two losses. The four unmatched owners brought the total to 9/19, below a majority for these draws. The geofence remained at 5/19. Judging consent at release time gave the same 9/19 and 5/19.

\textbf{Sensitivity to simulated responses (RQ3, H3).} Table~III and H3 in the main paper use one set of simulated responses. A post hoc chronological replay repeated the comparisons in Table~III and the threshold comparison in H3 with the ten paired sets of draws used in Table~\ref{tab:s-w2guard}. Labels arrived after 60 minutes, with the guard disabled and no prompt cap. The H3 geofence comparison was outside the scope of this sensitivity analysis.

When the system asked about all uncertain attributes, \arm{FROZEN} returned 93.6--96.4\% of permitted records, \arm{THR-TUNED} 94.1--95.7\%, \arm{GEOFENCE-CP} 93.6--97.1\% and \arm{GEOFENCE} 96.9--98.8\%. Relative to \arm{FROZEN}, the paired differences ranged from $-1.0$ to $0.7$ percentage points for \arm{THR-TUNED}, $-0.4$ to $2.0$ for \arm{GEOFENCE-CP} and $1.0$ to $4.2$ for \arm{GEOFENCE}. Unconsented disclosures varied little across runs, with 55--57 for \arm{FROZEN}, 191 for \arm{THR-TUNED}, four for \arm{GEOFENCE-CP} and 360--361 for \arm{GEOFENCE}.

With least-cost questioning, the H3 rule favoured \arm{THR-TUNED} for 9--14 of 19 owners, including 5--8 unmatched owners. This exceeded half of the owners in nine of the ten runs. Counting only unconsented releases, the rule favoured the threshold for 8--11 owners, including four unmatched owners, and exceeded half in eight runs. The original estimate of 9/19 lies near the lower end of this range. When we considered both utility and exposure, the threshold dominated for 1--4 matched owners and the frozen setting for 3--7. As the A1 comparison illustrates, variation in simulated responses can account for differences of about three percentage points in W2 utility.

\textbf{Owners with constant scores (RQ3).} For the two owners with constant scores, every threshold returned away alone, whereas the frozen sets missed none of their at-home records. Without these owners, the 0.99 threshold left four unconsented disclosures at 94.6\% utility. Three of the four frozen settings were worse on both measures, and the fourth returned 96.3\% of permitted records with 170 such disclosures (post hoc).

\textbf{Threshold that can abstain (RQ3).} For five owners, calibration misses exceeded 1\% at every tested threshold, and \arm{THR-TUNED} used 0.99. In a post hoc replay we instead kept both labels for every record of these owners. Under least-cost questioning, unconsented at-home disclosures fell from 191 to 67 and utility from 94.8\% to 94.1\%, while prompts rose from 592 to 1{,}070. For $\varepsilon=0.005$, 0.01 and 0.02, the frozen sets left 31, 58 and 82 such disclosures at 92.9\%, 92.6\% and 92.9\% utility. With this variant, the H3 rule favoured the threshold for 10/19 owners, or 7/19 when counting only unconsented releases.

\textbf{Gap shaping on fixed blocks (RQ4).} The primary analysis scores spans whose boundaries change under shaping. In this exploratory comparison we held the 4{,}178 target blocks and owner folds fixed. Each block lasted 15 minutes and was positive if it contained time at home. On W2 both attackers lost 0.07--0.12 AUC, with paired intervals excluding zero and 34--53\% fewer returned records. On W3a, shaping removed approximately 99\% of returns. Both AUC changes were $-$0.03, with intervals of $-$0.08 to 0.00 for the transcript model and $-$0.10 to 0.03 for the final-gap model.

\begin{table}[t]
\caption{Over-permissive policies accepted across 1{,}890 sessions per setting. Home counts accepted policies allowing at least one prohibited at-home situation. Lost counts failures to preserve an unconditional home prohibition among the 432 sessions that required one. $\eta$ is the probability of flipping a simulated response.}
\label{tab:s-rq5home}
\centering\footnotesize
\begin{tabular}{@{}lrrr@{}}
\toprule
Pipeline & Over-perm. & Home & Lost \\
\midrule
One call & 170 & 148 & 3 \\
Self-consistency & 175 & 152 & 3 \\
Pairwise, $p=0$ & 131 & 116 & 0 \\
Pairwise, $p=2$ & 67 & 61 & 0 \\
Pairwise, $p=4$ & 40 & 39 & 0 \\
Information gain, $p=0$ & 131 & 116 & 0 \\
Information gain, $p=2$ & 63 & 55 & 0 \\
Information gain, $p=4$ & 36 & 35 & 0 \\
Pairwise, $p=2$, $\eta=0.05$ & 89 & 80 & 5 \\
Pairwise, $p=4$, $\eta=0.05$ & 88 & 72 & 3 \\
\bottomrule
\end{tabular}
\end{table}

\textbf{Policies permitting access at home (RQ5).} With truthful responses, every accepted policy produced through questioning retained the required unconditional home prohibition (Table~\ref{tab:s-rq5home}). With a flip probability of 5\%, all 18 losses across both strategies and probe budgets (eight with pairwise questions and ten with information gain) occurred with \texttt{gpt-oss:20b}.

In the candidate-removal analysis of Section~S6, we removed all reference-equivalent candidates and disabled regeneration. Among incorrect acceptances, 77 of 207 permitted prohibited home access with no probes, compared with 30 of 120 with two and 18 of 60 with four.

\end{document}